\documentclass[11pt,a4paper]{article}
\usepackage[T1]{fontenc}
\usepackage{lmodern}
\usepackage[margin=27mm,top=26mm,bottom=27mm]{geometry}
\usepackage{amsmath,amssymb,amsthm,mathtools}
\usepackage[notrig]{physics}
\usepackage{mleftright}
\mleftright
\usepackage{microtype}
\usepackage{enumitem,needspace}
\usepackage[dvipsnames]{xcolor}
\usepackage[colorlinks=true,linkcolor=MidnightBlue,citecolor=MidnightBlue,urlcolor=MidnightBlue]{hyperref}
\usepackage{bookmark}
\hypersetup{pdftitle={Prescribing Bell Nonlocality of Wild Pure States with Fixed Marginals},pdfauthor={Huayu Liu},pdfkeywords={Bell nonlocality, wild pure states, Haag duality, type II\unichar{8321} factors}}
\setlist[enumerate]{leftmargin=*,topsep=4pt,itemsep=2pt,parsep=1pt}
\setlist[enumerate,1]{label=\textup{(\alph*)}}
\allowdisplaybreaks[1]
\newtheorem{theorem}{Theorem}[section]
\newtheorem{lemma}[theorem]{Lemma}
\newtheorem{prop}[theorem]{Proposition}
\newtheorem{cor}[theorem]{Corollary}
\theoremstyle{remark}
\newtheorem{remark}[theorem]{Remark}
\newtheorem*{remark*}{Remark}
\numberwithin{equation}{section}
\newcommand{\C}{\mathbb C}
\newcommand{\R}{\mathbb R}
\newcommand{\HH}{\mathcal H}
\newcommand{\KK}{\mathcal K}

\newcommand{\M}{\mathcal M}
\newcommand{\N}{\mathcal N}
\newcommand{\D}{\mathcal D}
\newcommand{\E}{\mathcal E}
\newcommand{\V}{\mathcal V}
\newcommand{\A}{\mathcal A}

\newcommand{\PP}{\mathcal P}
\newcommand{\T}{\mathcal T}
\newcommand{\id}{\mathbf 1}
\newcommand{\EE}{\mathbb E}
\newcommand{\vo}{\mathrm{ord}}
\newcommand{\vf}{\mathrm{fil}}
\newcommand{\ME}{\mathrm{ME}}
\newcommand{\fd}{\mathrm{fd}}
\newcommand{\CH}{\operatorname{CHSH}}

\newcommand{\Span}{\operatorname{span}}

\renewcommand{\ip}[2]{\left\langle #1,#2\right\rangle}
\renewcommand{\norm}[1]{\left\lVert#1\right\rVert}
\newcommand{\cidx}[2]{{\nulldelimiterspace=0pt\left.#1\middle\vert#2\right.}}
\newcommand{\restr}[2]{{\nulldelimiterspace=0pt\left.#1\right\rvert_{#2}}}
\newcommand{\doi}[1]{\href{https://doi.org/#1}{\mbox{\nolinkurl{doi:#1}}}}
\newcommand{\arx}[1]{\href{https://arxiv.org/abs/#1}{\mbox{arXiv:\nolinkurl{#1}}}}
\newcommand{\pre}[1]{\href{https://arxiv.org/abs/#1}{\nolinkurl{#1}}}

\DeclareMathOperator{\Rea}{Re}
\title{Prescribing Bell Nonlocality of Wild Pure States\\
with Fixed Marginals}
\author{Huayu Liu\\[3pt]
\small Dipartimento di Matematica, Politecnico di Milano\\
\small Piazza Leonardo da Vinci 32, I-20133 Milano, Italy\\
\small \href{mailto:huayu.liu@polimi.it}{\texttt{huayu.liu@polimi.it}}}
\date{}
\begin{document}
\maketitle
\vspace{-1.4em}

\begin{abstract}
A bipartite pure state is wild if no density operator on a tensor product
of local representation spaces reproduces all its product expectations.
We construct a fixed jointly irreducible pair of commuting type $\mathrm{II}_1$
factors whose vector states are wild. For every integer $m\ge1$, there is
an infinite-dimensional closed subspace on whose unit sphere both full
marginals are the normalized traces. Every density operator supported on
any of its tensor powers up to order $m$ is local in every finite Bell test,
even after arbitrary local filtering before the settings are chosen.
The subspace may depend on $m$.
We also prescribe the first copy number at which a violation occurs. Every positive
integer occurs under either the ordinary (unfiltered) or filtered rule,
and each fixed filtered order occurs with every sufficiently large ordinary
order. Each prescription holds on the entire unit sphere of an
infinite-dimensional closed subspace with the same marginals.

For every fixed copy number and finite scenario, varying the vector with
these marginals fixed gives sets of ordinary and filtered tables with the same
closures as finite-dimensional tables from maximally entangled and arbitrary
states, respectively. A single infinite-dimensional closed subspace whose
unit vectors have these marginals realizes every finite-dimensional quantum
table by filtering one copy. For each target, one experiment with positive
success probability realizes the target on the entire unit sphere; only Alice filters.
Hilbert space factorizations control covariance and deviations from matrix
models relative to the marginal probabilities, yielding exact local models
after filtering at every positive success probability and a locality
transfer theorem with fixed full marginals.
\end{abstract}



\section{Introduction}\label{sec:intro}

In a bipartite Bell experiment, two parties choose local measurements
and compare outcomes. Every entangled pure state on a finite-dimensional
tensor product violates the Clauser--Horne--Shimony--Holt (CHSH) inequality
for suitable measurements on one copy \cite{Gisin,GP}. For infinite systems,
the parties can be described by commuting algebras of observables.
Does pure-state entanglement still force a violation?

Let $\M,\N$ be commuting unital $C^*$-algebras on a Hilbert space $\HH$
with common identity $I$ and $\M\cap\N=\C I$. A pure state $\omega$
on $C^*\left(\M,\N\right)$ is \emph{wild} if no density operator on a
tensor product of local representation spaces reproduces $\omega\left(ab\right)$
for every $a\in\M$ and $b\in\N$
\cite[Definition~19 and Theorem~21]{Schmidt}.
In their discussion of CHSH, van Luijk, Schwonnek, Stottmeister and
Werner ask whether every wild bipartite pure state violates Bell's inequality
\cite[Section~6, after Eq.~(36)]{Schmidt}.

We answer this question in the negative and examine how far the Bell
behaviour can vary while both full local marginals remain fixed.
Our construction uses a single pair
of commuting type $\mathrm{II}_1$ factors $\M,\N$ generating $B\left(\HH\right)$
as a von Neumann algebra (\emph{joint irreducibility}). This gives local
tomography of normal states: all product expectations together determine
the density operator on $\HH$ \cite[Section~1.1 of the preprint]{Pur}.

We compare preparations whose two marginals are the normalized traces.
Thus the unconditioned statistics of every single-party measurement
are the same for all these preparations. Some of these wild pure states are local in every
finite one-copy Bell experiment, even after conditioning on the joint
success of arbitrary local filters chosen before the settings
(Corollary~\ref{cor:filtered-local}). For each finite copy cutoff, the
corollary gives an infinite-dimensional closed subspace such that every
density operator supported on any of its tensor powers up to that cutoff
is local under filtering; the subspace may depend on the cutoff.
For the same pair of algebras, the ordinary
one-copy CHSH supremum ranges over $\left[2,2\sqrt2\right]$ as the vector varies
with these two marginals fixed (Corollary~\ref{cor:chsh}). Here
\emph{ordinary} means without filtering.

Haag duality provides a rigidity statement against which to compare this behaviour. Let $\M'$
be the commutant of $\M$ in $B\left(\HH\right)$. Under Haag duality, $\N=\M'$,
a partial isometry in $\N$ relates vector purifications of the same
marginal on $\M$ \cite{Pur}. Hence two such vectors attain exactly the
same Bell tables with the same success probabilities under either rule
at every copy number (Proposition~\ref{prop:dual}). A subspace on whose
unit sphere both marginals are constant then has dimension at most one
(Corollary~\ref{cor:dualspace}).

\smallskip
\noindent\textbf{The first violation.}
Allowing each party to measure its own copies jointly leads to the
first-violation order: the least copy number at which a violation occurs
under the chosen rule. Theorem~\ref{th:orders} realizes each fixed positive
filtered first-violation order with every sufficiently large ordinary
first-violation order. In particular, every positive integer occurs
under either rule separately. For every $n\ge1$, one preparation can
violate CHSH after filtering one copy and first violate an ordinary
Bell inequality on $n$ copies. Each prescription holds on the entire
unit sphere of an infinite-dimensional closed subspace. All unit vectors
in this subspace, including normalized superpositions, have the same
two local marginals. Under each rule, locality holds at every earlier
power even for density operators supported on the corresponding tensor
power of the subspace. At the prescribed power for that rule, one
experiment witnesses a strict violation for all such preparations.

\smallskip
\noindent\textbf{The range of the tables.}
Fix a finite scenario and a copy number. As the vector varies with both
trace marginals fixed, the ordinary and filtered tables have, respectively,
the same closures as finite-dimensional tables from maximally entangled
vectors and arbitrary states (Theorem~\ref{th:range}(a)).

\begingroup
\setlength{\emergencystretch}{2em}
For filtered experiments, one infinite-dimensional closed subspace with
these marginals serves all finite-dimensional targets in all finite scenarios
(Theorem~\ref{th:range}(c)). For each target, one experiment on one copy has
positive success probability and realizes the target for every unit vector
in the subspace. Only Alice needs to filter.\par
\endgroup

\smallskip
\noindent\textbf{The accessible observables.}
Our pair satisfies $\N\subsetneq\M'$. Fix any one of the vectors that is local under
filtering, and allow Bob access to $\M'$. Ordinary one-copy measurements
now realize every table of a finite-dimensional maximally entangled
vector (Proposition~\ref{prop:commutant}). For this same vector, the
ordinary CHSH supremum therefore rises from $2$ to $2\sqrt2$.
This gives an operational consequence of enlarging the accessible
algebra, addressing the role of Haag duality in correlation experiments
discussed in \cite[Section~6]{Schmidt}.

Observable algebras in quantum field theory \cite{SW,SWt} and infinite
spin chains \cite{KMSW} motivate this comparison. For $\sigma$-finite
hyperfinite factors in Haag duality, neither of type~I, every normal
state on $B\left(\HH\right)$ has maximal CHSH supremum
\cite[Theorem~4.9 of the preprint]{KMSW}. Duality also enters
pure-state conversion \cite[Theorems~43 and~55]{Pure} and the realization
of marginal ensembles by measurements on the other algebra
\cite[Theorem~B]{SteeringCE}. Our local algebras are non-hyperfinite free
group factors. Half-chain algebras with finite-dimensional site algebras
have hyperfinite weak closures \cite[Section~2]{KMSW}. The construction
specifies observable algebras and states; a Hamiltonian realization or
a net indexed by spacetime regions would require additional structure.

\smallskip
\noindent\textbf{Locality transfer and exact table realization.}
To transfer locality, we must control observables outside the matrix subalgebras.
A small absolute error can become dominant after conditioning on a rare success,
and tables arbitrarily close to the local polytope can still violate a Bell
inequality.

Fix a bipartite density matrix $\sigma$ and an integer cutoff $m\ge1$.
Theorem~\ref{th:transfer} gives an infinite-dimensional closed subspace
$\D\subseteq\HH$ on whose unit sphere both full marginals are fixed.
The common one-copy restriction to the joint matrix algebra is obtained from $\sigma$
by an arbitrarily small admixture of the product of its marginals.
For $1\le j\le m$ and either rule, every density operator
supported on $\D^{\otimes j}$ is local with the full factors available
exactly when $\sigma^{\otimes j}$ is local; in each nonlocal case, one strict
witness works for all supported preparations. The full marginals are the
matrix marginals composed with trace-preserving conditional expectations,
and are the normalized traces when the matrix marginals are maximally mixed.

The proof has two parts, both based on the representation of
Section~\ref{sec:pair} and the exact independence condition of
Lemma~\ref{lem:wandering}. On an initial
subspace of $\HH$, product expectations factorize whenever one observable
belongs to a designated subgroup factor and the other ranges over the full
opposite factor. This independence ensures that the matrix realization
preserves the full marginals. Section~\ref{sec:compression} adds relative estimates
for locality transfer and the prescribed orders; Section~\ref{sec:range} uses
independence directly to realize tables exactly.

Small compression norms and trace duality for Haagerup's sphere inequality
\cite[Lemma~1.4]{Haag} give the following relative factorization
(Lemmas~\ref{lem:thin} and~\ref{lem:fourier}). Write $\tau_A,\tau_B$ for the
normalized traces on $\M,\N$. Given $\kappa>0$ and a finite copy cutoff,
we choose an infinite-dimensional closed subspace $\E\subseteq\HH$.
Every density operator supported on $\E$ induces a state $\varphi$ with
these full marginals for which there are real-linear maps $\mathsf F,\mathsf G$
from the respective self-adjoint parts of $\M,\N$ into a common real Hilbert
space such that, for positive $a\in\M$ and $b\in\N$,
\[
 \begin{aligned}
 &\varphi\left(ab\right)-\tau_A\left(a\right)\tau_B\left(b\right)
   =\ip{\mathsf F\left(a\right)}{\mathsf G\left(b\right)},\\
 &\norm{\mathsf F\left(a\right)}
   \le\sqrt{\kappa}\,\tau_A\left(a\right),\qquad
 \norm{\mathsf G\left(b\right)}\le\sqrt{\kappa}\,\tau_B\left(b\right).
 \end{aligned}
\]
The same conclusion, with tensor-product algebras and traces and the
same $\kappa$, holds for every density operator supported on any tensor
power of $\E$ up to the cutoff. For positive effects, trace $L^1$ norms
are trace probabilities, so the covariance is controlled relative to the
product of the marginal probabilities.

For $\kappa\le1/32$, an exterior-square identity factors the conditional
covariance into vectors centered with respect to the filtered marginals,
with norm bounds depending only on $\kappa$. A centered Krivine construction
\cite{Krivine,AN} gives exact local models at every positive success
probability (Lemma~\ref{lem:filter}). For locality transfer, analogous bounds relative
to the prescribed full marginals control the difference between the full product
expectations and those of the perturbed matrix model after applying the conditional
expectations. Its all-product component
absorbs the error at each relevant power, while sufficiently small
admixtures preserve the chosen strict matrix witnesses.

Entangled matrix states can be local for all projective measurements
\cite{Werner} or all positive-operator-valued measurements (POVMs)
\cite{Barrett}, and can remain local after arbitrary filtering \cite{Hirsch}.
Section~\ref{sec:powers} combines pairing, activation and grouping
\cite{ZC,Pal,CABV,QBH} with a low-probability label accessible to Alice
to separate the orders while preserving maximally mixed matrix marginals.
Proposition~\ref{prop:half} supplies the qubit model for the quantitative
bounds. We use ordinary tensor powers for copies; the pure anyonic examples
in \cite{Xu} use fusion spaces and braiding.

For exact table realization, we place maximally entangled states in countably
many pairs of matrix corners of increasing dimension, with matched support
traces and partitions of the identity on both sides.
Each pair gives an isometry from the initial subspace. The weighted sum of these isometries
preserves both full marginals: the squared moduli of the coefficients equal the support traces,
and orthogonality removes the local cross terms. Alice selects a corner and
applies a Schmidt filter.

\section{Experiments with fixed marginals}\label{sec:main}

\subsection{Ordinary and filtered experiments}
Throughout, Hilbert spaces are complex unless otherwise stated, with inner products linear in the second variable, and $I$ denotes the identity on the space in question.
Write $\Tr$ for the ordinary trace and $\tr_d=\Tr/d$ for the normalized
trace on $M_d=M_d\left(\C\right)$ with identity $I_d$ ($d\ge1$ an integer).
For an embedded matrix, $\Tr$ is computed in the original matrix space.
For a unit vector $\xi$, write $\omega_\xi\left(z\right)=\ip{\xi}{z\xi}$ for bounded
operators $z$ on its space.
A density operator is a positive trace-class operator $D$ of trace one.
It induces the state $z\mapsto\Tr\left(Dz\right)$. A state \emph{supported on}
a closed subspace means one induced by such a $D$ with range in that
subspace. An \emph{effect} is an operator $a$ with $0\le a\le I$.
A finite POVM is a list of effects summing to $I$.

In this subsection and the next, let $\M,\N$ be arbitrary
commuting von Neumann algebras on a Hilbert space $\HH$
with common identity $I$.
A finite scenario specifies finite nonempty ranges for Alice's setting
$x$ and outcome $i$, and Bob's setting $y$ and outcome $h$.
Sums over settings or outcomes run over their full ranges unless indicated otherwise.
Outcome sets may be enlarged by assigning zero effects to the added outcomes. A table $p$ of joint conditional probabilities is
\emph{local} if there are a probability space $\left(\Lambda,\mu\right)$ and
local response probabilities $p_A,p_B$ measurable in $\lambda\in\Lambda$ such that
\begin{equation}\label{eq:local}
 p\left(i,h\middle\vert x,y\right)=\int p_A\left(i\middle\vert x,\lambda\right)p_B\left(h\middle\vert y,\lambda\right)\,\mathrm{d}\mu\left(\lambda\right).
\end{equation}
These tables form the convex hull of the deterministic response pairs.
Thus nonlocality is equivalent to a strict violation of a linear Bell
inequality.

For a state $\omega$ on $C^*\left(\M,\N\right)$, take positive lists
$\left(a_{\cidx{i}{x}}\right)_i$ in $\M$ and $\left(b_{\cidx{h}{y}}\right)_h$ in $\N$.
Choose their respective totals $A,B$ before the settings are chosen, so that for every $x,y$,
\begin{equation}\label{eq:totals}
 \sum_i a_{\cidx{i}{x}}=A\le I,\qquad \sum_h b_{\cidx{h}{y}}=B\le I,\qquad
 p_{\rm succ}=\omega\left(AB\right)>0 .
\end{equation}
The \emph{filtered} rule allows any such pair $A,B$.
The \emph{ordinary} rule requires $A=B=I$, so both lists are POVMs.
In either case the reported table is
\begin{equation}\label{eq:filter}
 p\left(i,h\middle\vert x,y\right)=\dfrac{\omega\left(a_{\cidx{i}{x}}b_{\cidx{h}{y}}\right)}{p_{\rm succ}}.
\end{equation}
A state is local under a rule if every finite experiment under that
rule yields a local table. The success probability may be arbitrarily
small, and the local model may depend on $A,B$.

A local filter with successful Kraus operator $K\in\M$, $\norm K\le1$,
followed at setting $x$ by a POVM $\left(E_{\cidx{i}{x}}\right)_i$ in $\M$,
gives effects $K^*E_{\cidx{i}{x}}K$ with total $K^*K$. Conversely, in
the von Neumann algebra $\M$, every family in \eqref{eq:totals} is
obtained from the single filter $K=A^{1/2}$ and suitable POVMs via
\begin{equation}\label{eq:pull}
 a_{\cidx{i}{x}}=A^{1/2}E_{\cidx{i}{x}}A^{1/2}.
\end{equation}
The same holds for Bob. A proof of this factorization is given in
Appendix~\ref{app:rules}. A fixed subunital completely positive map from a unital
output algebra into $\M$ also pulls POVMs back to such positive lists,
with total equal to the image of the identity. Thus the rule also covers
successful local operations with several Kraus operators. The same holds
on Bob's side.

For each integer $j\ge1$, Alice and Bob may each perform joint measurements
across their own copies in the respective algebras $\M_j=\M^{\bar\otimes j}$ and $\N_j=\N^{\bar\otimes j}$
on $\HH^{\otimes j}$. If a preparation $\omega$ is induced by a density
operator $D$, then $\omega^{\otimes j}$ is induced by $D^{\otimes j}$,
with restriction to the relevant algebra understood. For such an $\omega$, let $s=\vo$ for the ordinary rule and $s=\vf$
for the filtered rule. Define the first-violation order by
\begin{equation}\label{eq:order}
 k_s\left(\omega\right)=\min\left\{j\ge1:\omega^{\otimes j}\text{ gives a nonlocal table under }s\right\},
 \qquad \min\varnothing=\infty .
\end{equation}
For matrix preparations we identify a density matrix with its state
and group tensor factors by party. Copies may be discarded, and
$k_{\vf}\left(\omega\right)\le k_{\vo}\left(\omega\right)$.

When measurements are restricted to unital $C^*$-subalgebras,
requiring both the local filter operators and the subsequent POVMs to belong
to those subalgebras gives positive lists with setting-independent totals.
Allowing every such positive list gives a potentially larger
class of experiments, since the factorization \eqref{eq:pull} supplies POVMs in
the ambient von Neumann algebras.

\subsection{The role of Haag duality}
The next two statements follow from the standard partial-isometry
relation between vector purifications of one marginal
\cite[Section~3 of the preprint]{Pur}.
\begin{prop}\label{prop:dual}
Suppose $\N=\M'$ and unit vectors $\xi,\zeta$ have the same marginal
on $\M$. For every $j\ge1$ and either rule, any experiment on
$\zeta^{\otimes j}$ can be reproduced on $\xi^{\otimes j}$ with Alice's
measurements and the success probability unchanged, and conversely.
\end{prop}
\begin{proof}
The map $a\xi\mapsto a\zeta$, for $a\in\M$, preserves inner products
by equality of the marginals. It extends to an isometry between the
two cyclic subspaces, both of which reduce $\M$. Extending this isometry by zero on
$\overline{\M\xi}^{\perp}$ gives a partial isometry $v\in\M'=\N$
with $v\xi=\zeta$ and $v^*v\xi=\xi$.
For $v_j=v^{\otimes j}$ and any normal state $\chi$ on $\N_j$, transform
Bob's lists by the positive unital map $T:\N_j\to\N_j$ defined by
$T\left(b\right)=v_j^* b v_j+\chi\left(b\right)\left(I-v_j^*v_j\right)$. The transformed lists have common
total $T\left(B\right)\le I$. The second term annihilates $\xi^{\otimes j}$, and $v_j$
commutes with $\M_j$, so all joint expectations agree. Interchanging the
vectors gives the converse.
\end{proof}
\begin{cor}\label{cor:dualspace}
Under Haag duality, a closed subspace on whose unit sphere both
marginals are constant has dimension at most one.
\end{cor}
\begin{proof}
If $\xi,\zeta$ were orthogonal unit vectors in the subspace,
polarization on Bob's side would give $\ip{\zeta}{b\xi}=0$ for
$b\in\N$. The preceding construction, however, gives $v\in\N$ with
$v\xi=\zeta$ and hence $\ip{\zeta}{v\xi}=1$, a contradiction.
\end{proof}

For finite-dimensional tensor-product subsystems, an isometry cannot
send every input unit vector to a bipartite vector with two
input-independent marginals unless its input space has dimension at most one;
this is the no-masking theorem \cite[Theorem~3]{Masking}.
Corollary~\ref{cor:dualspace} gives the corresponding obstruction for
commuting algebras in Haag duality.

\subsection{Locality and the first violation}
Let $G=\mathbb F_r$ be the free group of rank $2\le r<\infty$
with identity $e$, reduced length $\left\lvert g\right\rvert$ and left regular representation $\lambda$ given by
$\lambda_g\delta_z=\delta_{gz}$ on the standard basis of $\ell^2\left(G\right)$. Put
$\A=C^*_{\mathrm r}\left(G\right)$ (the reduced group algebra) and $L\left(G\right)=\A''$.
In a unital representation of $\A\otimes_{\min}\A$ write $U_g,W_h$ ($g,h\in G$)
for the images of $\lambda_g\otimes I,I\otimes\lambda_h$ and
$\M,\N$ for the respective local weak closures. Logarithms are natural.

Our first conclusion is that some wild pure states remain local after arbitrary
one-copy filtering, with both full trace marginals fixed. In one fixed
representation, every positive integer can also occur as the
first-violation order under either rule. Each fixed filtered order can
be combined with every sufficiently large ordinary order.
The next theorem gives an explicit region in which these orders can be
prescribed jointly. Corollary~\ref{cor:filtered-local} isolates the local
counterexample and its extension to any finite copy cutoff;
Theorem~\ref{th:range} describes the attainable finite Bell tables.

\begin{theorem}[Prescribing the first violation]\label{th:orders}
There is an irreducible representation of $\A\otimes_{\min}\A$
on a separable Hilbert space $\HH$ with local weak closures $\M,\N$
both isomorphic to the type $\mathrm{II}_1$ factor $L\left(G\right)$,
such that the following holds.
Denote their normalized traces by $\tau_A,\tau_B$.
For every pair of positive integers $p,n$ satisfying
\begin{equation}\label{eq:region}
 1\le p\le\left\lceil\dfrac{n}{30\log\left(2n\right)}\right\rceil,
\end{equation}
there is an infinite-dimensional closed subspace $\D\subseteq\HH$
in this same representation. Every unit vector $\xi\in\D$ induces
a wild pure state on $C^*\left(\M,\N\right)$ with marginals $\tau_A,\tau_B$ and
\[
 k_{\vf}\left(\omega_\xi\right)=p,\qquad k_{\vo}\left(\omega_\xi\right)=n.
\]
\emph{Uniformity on the subspace.}
Every state supported on $\D^{\otimes j}$ is local
under the filtered rule when $1\le j<p$, and under the ordinary rule
when $1\le j<n$. At power $p$, one filtered experiment gives a strict
violation for every state supported on $\D^{\otimes p}$;
at power $n$, one ordinary experiment does so on $\D^{\otimes n}$.
The filtered experiment can be a CHSH test when $p=1$.
\end{theorem}

\emph{Extension to the reduced group algebras.}
For the same subspaces in Theorem~\ref{th:orders}, the prescribed orders
and all the uniformity assertions remain valid when, at each power
$j\ge1$, each party is restricted to the minimal $j$-fold tensor power
of its represented copy of $\A$.
The filtered witnesses use filter operators and subsequent POVMs in
the reduced algebras, whereas the locality assertions allow all positive
lists there with the totals in \eqref{eq:totals}.
This extension is proved together with the theorem in
Section~\ref{sec:powers}.

The region \eqref{eq:region} is sufficient for the joint prescription.
It remains open whether every pair of positive integers $p,n$ with
$1\le p\le n$ can be realized as the filtered and ordinary
first-violation orders, respectively, of a vector state in this
representation with both trace marginals fixed; see Section~\ref{sec:end}.

From now on, fix this representation and its traces $\tau_A,\tau_B$.
For $j\ge1$, write $\M_j,\N_j$ for its local $j$-fold von Neumann tensor
powers and set $\tau_{A,j}=\tau_A^{\otimes j}$,
$\tau_{B,j}=\tau_B^{\otimes j}$.
Section~\ref{sec:pair} proves that every unit vector in $\HH$ gives
a wild pure state on both $\A\otimes_{\min}\A$ and $C^*\left(\M,\N\right)$.

\emph{Individual orders.}
For any integer $k\ge1$, the choice $\left(p,n\right)=\left(1,k\right)$ in
\eqref{eq:region} gives ordinary order $k$; taking $p=k$ and then
choosing $n$ sufficiently large gives filtered order $k$.
Both choices retain the uniformity assertions and the conclusions for the reduced algebras.
The subspace may depend on the rule and the prescribed order.
Since the unit sphere of each such subspace has constant marginals on
both sides, Corollary~\ref{cor:dualspace} gives $\N\subsetneq\M'$.

\begin{cor}[Wild pure states local under filtering]\label{cor:filtered-local}
In the representation of Theorem~\ref{th:orders}, for every integer $m\ge1$ there is an
infinite-dimensional closed subspace $\E\subseteq\HH$ with the following properties.
For every $j\ge1$, each state $\varphi$ supported on $\E^{\otimes j}$ has
full marginals $\restr{\varphi}{\M_j}=\tau_{A,j}$ and $\restr{\varphi}{\N_j}=\tau_{B,j}$.
For $1\le j\le m$, every such state is local under arbitrary local filtering
with measurements in the full factors $\M_j,\N_j$.
Every unit vector $\xi\in\E$ induces a wild pure state on $C^*\left(\M,\N\right)$
and on $\A\otimes_{\min}\A$. Their one-copy locality gives a negative answer to
the question of van Luijk, Schwonnek, Stottmeister and Werner as to whether every
wild pure bipartite state violates Bell's inequality
\cite[Section~6, after Eq.~(36)]{Schmidt}.
\end{cor}
A direct proof is given in Section~\ref{sec:transfer}.

\subsection{Attainable Bell tables}
We compare the tables obtained by varying the vector with those
attainable from a single preparation.

Let $\T$ be the set of unit vectors in $\HH$ with marginals $\tau_A,\tau_B$.
Given a fixed finite scenario, a pair of local algebras, a state $\omega$ on
the joint algebra, and $s\in\left\{\vo,\vf\right\}$,
write $\PP_s\left(\omega\right)$ for the set of tables obtained from $\omega$ under rule $s$.
Write $\PP_{\fd}$ for the set of ordinary tables obtained from arbitrary
finite-dimensional bipartite states. Write $\PP_{\ME}$ for the set of ordinary
tables obtained from maximally entangled vectors
$\Phi_d=d^{-1/2}\sum_{i=1}^d e_i\otimes e_i$, $d\ge1$, in the standard
basis of $\C^d$, and set $P_d=\ketbra{\Phi_d}{\Phi_d}$. Both sets allow general
POVMs \cite[Definition~5.1 and Lemma~5.2 of the preprint]{AR}. All closures below are taken in the finite-dimensional Euclidean space
of tables for the specified scenario.

\begin{theorem}[Attainable tables]\label{th:range}
In the representation of Theorem~\ref{th:orders}, the following hold.
\begin{enumerate}
\item \emph{Varying the vector.} For every $j\ge1$ and every finite scenario,
\begin{equation}\label{eq:rangeo}
 \overline{\bigcup_{\xi\in\T}\PP_{\vo}\left(\omega_\xi^{\otimes j}\right)}
 =\overline{\PP_{\ME}},\qquad
 \overline{\bigcup_{\xi\in\T}\PP_{\vf}\left(\omega_\xi^{\otimes j}\right)}
 =\overline{\PP_{\fd}} .
\end{equation}
These equalities also hold for the respective represented reduced group
algebras and their minimal tensor powers. For filtered tests this holds
both when the filter operators and subsequent POVMs are required to lie
in those algebras and when all positive lists there with the totals in
\eqref{eq:totals} are allowed.
\item \emph{Common realizations of finitely many targets.}
For any finite list of ordinary targets in $\PP_{\ME}$ and filtered
targets in $\PP_{\fd}$, possibly in different scenarios, there is an
infinite-dimensional closed subspace with unit sphere in $\T$.
For each target, a single one-copy experiment with the full factors
realizes it exactly under the specified rule for every unit vector
in this subspace.
\item \emph{One subspace for all filtered targets.}
There is an infinite-dimensional closed subspace $\D\subseteq\HH$
with unit sphere in $\T$ such that, for every finite scenario and every
target in $\PP_{\fd}$ in that scenario, a single one-copy filtered
experiment with the full factors realizes the target exactly for every
unit vector in $\D$. Only Alice needs to filter.
\end{enumerate}
\end{theorem}

The finite-dimensional realizations used for approximation may depend on the experiment;
wildness excludes a single density-operator realization of all product
expectations on separate tensor factors.

The two closures in Theorem~\ref{th:range}(a) are already distinct for
three settings and two outcomes per party. An explicit separating Bell
inequality is discussed in Section~\ref{sec:exact-tables}.

The next comparison uses the standard right action for vectors whose
Alice marginal is tracial; \cite[Proposition~6.3]{CKLT} relates such vectors
to maximal entanglement.
\begin{prop}[Enlarging Bob's algebra]\label{prop:commutant}
For every $\xi\in\T$ and every finite scenario, ordinary one-copy
measurements in $\left(\M,\M'\right)$ on $\omega_\xi$ realize every
table in $\PP_{\ME}$. The vector and its marginals on the original
pair $\left(\M,\N\right)$ remain fixed; no trace condition is imposed
on its marginal on $\M'$.
\end{prop}

\begin{proof}
Fix $\xi\in\T$ and a target table of $\Phi_d$, where $d\ge1$ is an integer.
Choose a unital copy of $M_d$ in $\M$, identified with the matrix algebra,
and POVMs $\left(E_{\cidx{i}{x}}\right)_i$, $\left(F_{\cidx{h}{y}}\right)_h$
in this copy realizing the target.
Identify $\mathcal H_\xi=\overline{\M\xi}$ with $L^2\left(\M,\tau_A\right)$
by $a\xi\mapsto a$ for $a\in\M$.
On this space write $R_b\left(a\xi\right)=ab\xi$ for right multiplication
($a,b\in\M$), which commutes with $\M$.
The transpose below is taken in the standard basis of the chosen matrix algebra.
Alice uses $E_{\cidx{i}{x}}$ and Bob uses $R_{F_{\cidx{h}{y}}^{\mathsf T}}$.
Since $\mathcal H_\xi$ reduces $\M$, extending each of Bob's POVMs by a scalar
POVM on $\mathcal H_\xi^\perp$ gives a POVM in $\M'$.
As $\restr{\tau_A}{M_d}=\tr_d$, for $E,F\in M_d$ we have
\[
 \ip{\xi}{ER_{F^{\mathsf T}}\xi}
 =\tau_A\left(EF^{\mathsf T}\right)
 =\tr_d\left(EF^{\mathsf T}\right)
 =\ip{\Phi_d}{\left(E\otimes F\right)\Phi_d}.\qedhere
\]
\end{proof}

For a vector in Theorem~\ref{th:orders} with filtered order at least two,
ordinary one-copy experiments on $\left(\M,\N\right)$ are local. Proposition~\ref{prop:commutant}
shows that a maximally entangled qubit table can be realized on the same
vector when Bob's algebra is enlarged to $\M'$. Thus this enlargement raises its ordinary
CHSH supremum from $2$ to $2\sqrt2$.

\subsection{Operational scope of the filtered rule}
\begin{remark}\label{rem:experiment-rules}
Let $\mathcal R,\mathcal S$ be commuting von Neumann algebras on a
Hilbert space $\KK$ with common identity $I$, and let $\rho$ be a
state on $C^*\left(\mathcal R,\mathcal S\right)$. Apply
\eqref{eq:totals}--\eqref{eq:filter} with
$\left(\mathcal R,\mathcal S,\rho\right)$ in place of $\left(\M,\N,\omega\right)$.

\emph{Filters and positive lists.}
Every finite family of positive lists in $\mathcal R$ with common
total $A\le I$ is obtained from the single filter $A^{1/2}$ followed
by POVMs in $\mathcal R$, as in \eqref{eq:pull}.
Conversely, a fixed filter followed by POVMs gives positive lists with
a common total. The same assertions hold in $\mathcal S$.

\emph{A common probability law at fixed filters.}
Fix effects $A\in\mathcal R$, $B\in\mathcal S$ with $\rho\left(AB\right)>0$,
and regard each finite decomposition of $A$ or $B$ into positive
operators as a setting of the corresponding party. If all finite
selections of these settings give local tables, one probability law
on assignments of outcomes to all the settings realizes
\eqref{eq:filter} for this pair $A,B$.

\emph{Operations before the settings.}
Suppose $\rho$ is local under every filtered test. Consider finitely many
rounds of local Kraus operations and classical communication before
the settings are chosen, with a finite set of transcripts. The parties
may use shared randomness and an ancillary density operator separable
across the parties, prepared independently of the system and the
settings. Conditioning on any positive-probability set of successful
transcripts gives a local table.

The three assertions are proved in Appendix~\ref{app:rules}.
\end{remark}

\section{The fixed representation}\label{sec:pair}

We construct the representation of Theorem~\ref{th:orders} using
a cyclic vector in an orthogonal direct sum indexed by $G$.
We also require a coefficient bound that is summable
over word lengths. To prescribe the first violation, we apply matrix operators to
subspaces of the summand at $e$.

\subsection{A cyclic vector from the boundary of the tree}
Let $S$ consist of the $r$ generators of $G$ and their inverses.
Put $q=2r-1$, and let $X$ be the space of infinite reduced words. Choose the
first letter uniformly from $S$ and each subsequent letter uniformly
from the $q$ allowed successors. Denote the
resulting probability measure by $\nu$. The cylinder $\left[u\right]$ of words
starting with a nonempty reduced word $u$ has measure
$\nu\left(\left[u\right]\right)=q^{1-\left\lvert u\right\rvert}/\left(q+1\right)$. The group acts by left concatenation and reduction.

For $g\in G$ and $x=x_1x_2\cdots\in X$, let $c\left(g,x\right)$ be the length of their common
prefix.
On $\KK=L^2\left(X,\nu\right)$, we use the spherical boundary representation at
parameter $1/2$ \cite[Theorem~2(iii) and Section~3]{FP}. For $F\in\KK$ and $\nu$-almost every $x$,
\begin{equation}\label{eq:boundary}
 \left(\pi\left(g\right)F\right)\left(x\right)=q^{c\left(g,x\right)-\left\lvert g\right\rvert/2}F\left(g^{-1}x\right).
\end{equation}
To check unitarity, note that the inverse image of $\left[u\right]$ for $\left\lvert u\right\rvert>\left\lvert g\right\rvert$ is $\left[g^{-1}u\right]$,
where the prefix is reduced. The ratio of the preimage measure to the cylinder measure is
$q^{2c\left(g,x\right)-\left\lvert g\right\rvert}$ for $x\in\left[u\right]$. This gives the Radon--Nikodym
derivative of $g_*\nu$ and proves unitarity and the representation
law. Write $\id_E$ for the indicator of a set or event $E$. For the constant unit vector $w=\id$ and $\left\lvert g\right\rvert=k$ we obtain
\begin{equation}\label{eq:f}
 f_k:=\ip{w}{\pi\left(g\right)w}
 =q^{-k/2}\left(1+\sum_{i=1}^k\left(q^i-q^{i-1}\right)\dfrac{q^{1-i}}{q+1}\right)
 =\left(1+\dfrac{q-1}{q+1}k\right)q^{-k/2}.
\end{equation}
The sum follows from the probability that $c\left(g,x\right)\ge i$. For $k\ge1$, let
$g^-$ denote $g$ without its last letter. Since the prefix lengths
for $g$ and $g^-$ agree outside $\left[g\right]$,
\[
 q^{k/2}\pi\left(g\right)w-q^{\left(k-1\right)/2}\pi\left(g^-\right)w=\left(q-1\right)q^{k-1}\id_{\left[g\right]} .
\]
Thus $w$ is cyclic by density of the cylinder functions.

Let $\rho$ be the right regular representation of $G$.
On $\HH=\ell^2\left(G\right)\otimes\KK$, with fiber $\delta_z\otimes\KK$ at $z\in G$, set
\begin{equation}\label{eq:rep}
 U_g=\lambda_g\otimes\pi\left(g\right),\qquad
 W_h=\rho_h\otimes I,\qquad \rho_h\delta_z=\delta_{zh^{-1}},
 \qquad \Omega=\delta_e\otimes w .
\end{equation}
These are the commuting actions of the group bimodule associated
with $\pi$, up to the order of the tensor factors
\cite[Example~5.4(1) of the preprint]{Penneys}. We have
\begin{equation}\label{eq:root}
 U_g W_h\Omega=\delta_{gh^{-1}}\otimes\pi\left(g\right)w,\qquad
 \omega_\Omega\left(U_gW_h\right)=\id_{\left\{g=h\right\}}f_{\left\lvert g\right\rvert}.
\end{equation}
Since $w$ is cyclic for $\pi$, for each $z\in G$ the vectors with
$h=z^{-1}g$ span a dense subspace of $\delta_z\otimes\KK$.
Thus $\Omega$ is jointly cyclic.

\begin{lemma}\label{lem:min}
The commuting actions in \eqref{eq:rep} define a representation of
$\A\otimes_{\min}\A$.
\end{lemma}
\begin{proof}
Weak containment of $\pi$ in the regular representation
\cite[Remark~2.3(1) of the preprint]{IKS} and the conditional expectation onto
the reduced algebra of the diagonal subgroup of $G\times G$,
obtained by applying the positive-definite multiplier construction of
\cite[Lemma~1.1 and pp.~288--289]{Haag} to the subgroup indicator,
imply the claim. For a direct proof, we approximate
the coefficients in \eqref{eq:root} using unit vectors in the spatial regular
representation, indexed by integers $R\ge1$:
\[
 \zeta_R=Z_R^{-1/2}\sum_{\left\lvert z\right\rvert\le R}q^{-\left\lvert z\right\rvert/2}\delta_z\otimes\delta_z,
 \qquad Z_R=1+\dfrac{R\left(q+1\right)}{q} .
\]
Their coefficients at $\lambda_g\otimes\lambda_h$ vanish when $g\ne h$.
For $g=h$ of length $k$, each $z$ with $\left\lvert z\right\rvert,\left\lvert gz\right\rvert\le R$ contributes
$Z_R^{-1}q^{-\left\lvert z\right\rvert}q^{i\left(g,z\right)-k/2}$, where $i\left(g,z\right)$ counts the
cancellations in $gz$. On each sphere with
$k\le \left\lvert z\right\rvert\le R-k$, the uniform probability that $i\left(g,z\right)\ge l$ is
$q^{1-l}/\left(q+1\right)$ for $1\le l\le k$. Hence the average of the last factor
is $f_k$ by \eqref{eq:f}. The omitted spheres have total weight
$O_k\left(R^{-1}\right)$, while the last factor is at most $q^{k/2}$. The coefficients
therefore converge to those in \eqref{eq:root}. By density of the group polynomials, these limits define a state on
$\A\otimes_{\min}\A$. Its cyclic
representation is unitarily equivalent to \eqref{eq:rep}, since the
corresponding group vectors have the same Gram matrix
and dense spans.
\end{proof}

\subsection{Why the two actions are jointly irreducible}

The irreducibility of $\pi$ is classical \cite[Theorem~5]{FP}.
For the associated group bimodule, invariant subspaces need not arise
from those of $\pi$ \cite[Example~5.4(1) of the preprint]{Penneys}.
We prove joint irreducibility by isolating the line spanned by $\Omega$.
Set
\[
 D=\sum_{s\in S} U_s W_s,\qquad t=2\sqrt q .
\]

\begin{lemma}\label{lem:irred}
We have $\ker\left(D-tI\right)=\C\Omega$. Consequently the joint representation
is irreducible.
\end{lemma}
\begin{proof}
On the fiber at $e$, the operator $D$ acts as
$\sum_{s\in S}\pi\left(s\right)$. Let $\theta:X\to X$ delete the first letter of an
infinite word and define $V:\KK\to\KK$ by $VF=F\circ\theta$. By stationarity, $V$ is an
isometry. Conditioning on the tail gives
\[
 \left(V^*F\right)\left(x\right)=\dfrac1q\sum_{s\in S,\ s\ne x_1^{-1}} F\left(sx\right),\qquad
 \sum_{s\in S}\pi\left(s\right)=\sqrt q\,\left(V+V^*\right).
\]
The second identity follows by separating the unique cancelling term
in \eqref{eq:boundary}. If $F$ is an eigenvector of this sum with eigenvalue $t$, the isometry property gives
$\norm{VF-F}^2=2\norm F^2-2\Rea\ip F{VF}=0$. To identify the fixed vectors, we use ergodicity of the shift.
Indeed, the transition matrix is doubly stochastic and its square has
strictly positive entries, since at most two letters are forbidden in
the intermediate position. Its powers converge to the uniform transition matrix.
This proves mixing first for cylinder functions and then for all $L^2$
functions. Thus only constants are fixed, and $Vw=V^*w=w$.

It remains to exclude eigenvectors with eigenvalue $t$ supported on the fibers at $z\ne e$.
Each $U_sW_s$ sends $z$ to $szs^{-1}$ and acts on the fiber by $\pi\left(s\right)$. If $v=\left(v\left(z\right)\right)_{z\ne e}$ is an eigenvector of $D$
on these fibers with eigenvalue $t$, put $u\left(z\right)=\norm{v\left(z\right)}_{\KK}$, so $u\in\ell^2\left(G\setminus\left\{e\right\}\right)$. The triangle inequality gives
\[
 tu\le Cu,\qquad \left(Cf\right)\left(z\right)=\sum_{s\in S}f\left(szs^{-1}\right)\quad\left(z\ne e\right),
\]
where $C$ acts on scalar functions on $G\setminus\left\{e\right\}$.
For this purpose, compare $u$ with $p\left(z\right)=q^{-\left\lvert z\right\rvert/4}$.
If the first and last letters of $z$ are
inverses, one move shortens the word by two and $q$ moves lengthen
it by two. For a cyclically reduced word, two moves preserve the
length and $q-1$ lengthen it by two. Hence
\[
 \dfrac{\left(Cp\right)\left(z\right)}{p\left(z\right)}=
 \begin{cases}
  2\sqrt q, & z\text{ is not cyclically reduced},\\
  2+\dfrac{q-1}{\sqrt q}<2\sqrt q, & z\text{ is cyclically reduced}.
 \end{cases}
\]
To identify the equality case, we use the discrete ground-state
transform \cite[Proposition~4.8 of the preprint]{KPP}.
Put $z_s=szs^{-1}$. Pairing each oriented edge
$\left(z,s\right)$ with its reverse $\left(z_s,s^{-1}\right)$ gives
\[
 0\ge t\norm u_2^2-\ip u{Cu}
 =\sum_{z\ne e}\left(t-\dfrac{\left(Cp\right)\left(z\right)}{p\left(z\right)}\right)u\left(z\right)^2
 +\dfrac12\sum_{z\ne e,\,s\in S}p\left(z\right)p\left(z_s\right)
       \left(\dfrac{u\left(z\right)}{p\left(z\right)}-\dfrac{u\left(z_s\right)}{p\left(z_s\right)}\right)^2 .
\]
The expansion converges absolutely since the edge ratios are bounded
and $u\in\ell^2$. Both sums are nonnegative, so $u$ vanishes on
cyclically reduced words and $u/p$ is constant along each edge.
Successively removing inverse endpoints connects each word to a cyclically
reduced word, so $u=0$.

It follows that every operator in the joint commutant preserves $\C\Omega$.
As in \cite[proof of Theorem~2.6]{Paschke}, cyclicity forces each such
operator to be scalar on $\HH$.
\end{proof}

The unitary acting on the fiber at $z$ by $\pi\left(z^{-1}\right)$ conjugates
$U_g$ to $\lambda_g\otimes I$, and inversion identifies $\rho$ with
$\lambda$. Both local closures are therefore isomorphic to $L\left(G\right)$.
The Fourier coefficients of a central element are square-summable
and constant on conjugacy classes. All classes except $\left\{e\right\}$ are
infinite, so the coefficients vanish off $e$. The regular trace is faithful, so these
infinite-dimensional factors are of type $\mathrm{II}_1$.
Under the same unitary, $\M'$ becomes
$\lambda\left(G\right)'\,\bar\otimes\, B\left(\KK\right)$. It is properly
infinite since $\KK=L^2\left(X,\nu\right)$ is infinite-dimensional. As $\N$ is finite and
commutes with $\M$, we have $\N\subsetneq\M'$.

Every nonzero vector is cyclic for the irreducible joint representation.
Thus every unit vector gives a pure state, both on
$\A\otimes_{\min}\A$ and on $C^*\left(\M,\N\right)$. In either case, the local
closures in the cyclic representation are the two factors identified above.
By \cite[Theorem~21 and Lemma~23(2)]{Schmidt}, the pure state is wild.
It is also entangled. Indeed, a pure state in the weak-star-closed
convex hull of product states would be a product state by the
converse to the Krein--Milman theorem, since the product states are
weak-star compact. Such a product state has a spatial realization.

\section{Subspaces with small matrix coefficients}\label{sec:compression}

We obtain the matrix algebras from a subgroup. Inside the fiber at
$e$, we impose exact independence from these algebras and control
the remaining covariance for arbitrary measurements in the full factors.

\subsection{An exact independence condition}\label{sec:independence}

Choose distinct generators $a,b$ from the free basis defining the word
length, and put
\begin{equation}\label{eq:subgroup}
 H=\left\langle a b^2a^{-1},\, a^2 b^2a^{-2}\right\rangle,\qquad
 Y=\left[a^6b\right] .
\end{equation}
Set $\M_0=\left\{U_h:h\in H\right\}''$ and
$\N_0=\left\{W_h:h\in H\right\}''$.
We regard $L^2\left(Y,\nu\right)$ as a closed subspace of $\KK$ by
extension by zero to $X$.

\begin{lemma}[Exact independence from a wandering cylinder]\label{lem:wandering}
The two elements displayed in \eqref{eq:subgroup} freely generate $H$,
and $\M_0,\N_0$ are type $\mathrm{II}_1$ factors. Moreover,
\begin{equation}\label{eq:wandering}
 zY\cap Y=\varnothing
 \qquad\left(z\in H\setminus\left\{e\right\}\right).
\end{equation}
For any closed subspace $\V\subseteq L^2\left(Y,\nu\right)$, put
$\E=\delta_e\otimes\V$. For every integer $j\ge1$, each state
$\varphi$ induced by a density operator on $\HH^{\otimes j}$ with
range in $\E^{\otimes j}$ has the full marginals
\[
 \restr{\varphi}{\M_j}=\tau_{A,j},\qquad
 \restr{\varphi}{\N_j}=\tau_{B,j},
\]
and satisfies
\begin{equation}\label{eq:indep}
 \varphi\left(xy\right)=\tau_{A,j}\left(x\right)\tau_{B,j}\left(y\right)
\end{equation}
whenever $x\in\M_0^{\bar\otimes j}$ and $y\in\N_j$, or
$x\in\M_j$ and $y\in\N_0^{\bar\otimes j}$.
\end{lemma}
\begin{proof}
A nonempty reduced product in the two displayed generators, with adjacent
powers of the same generator collected, has the form
\[
 a^{i_1} b^{2n_1}
 \left(\prod_{\ell=2}^k a^{i_\ell-i_{\ell-1}} b^{2n_\ell}\right)
 a^{-i_k},
\]
where $k\ge1$, the $i_\ell\in\left\{1,2\right\}$ alternate and the $n_\ell$ are
nonzero integers. This is a nonempty reduced word, proving freeness.
For any $x\in Y$, multiplication by this word cancels its final
$a^{-i_k}$ with precisely $i_k\le2$ of the first six letters of $x$.
At least four initial $a$'s of $x$ remain, so no $b$-block disappears.
The product therefore starts with $a^{i_1}b^{2n_1}$, whose initial run
of $a$'s has length at most two. It cannot belong to $Y$, proving
\eqref{eq:wandering}.
Since $H$ is a nonabelian free group and each local action restricts
to a multiple of its regular representation, $\M_0,\N_0$ are
type $\mathrm{II}_1$ factors.

For $\V,\E$ as in the statement, let $P:\KK\to\V$ be the orthogonal
projection. The support of $\pi\left(z\right)\V$ lies in $zY$, so
\eqref{eq:wandering} gives
\begin{equation}\label{eq:zero}
 \restr{P\pi\left(z\right)}{\V}=0\qquad \left(z\in H\setminus\left\{e\right\}\right).
\end{equation}
Under the identification of $\E$ with $\V$, the compression of
$U_gW_h$ to $\E$ is
$\id_{\left\{g=h\right\}}\restr{P\pi\left(g\right)}{\V}$ for $g,h\in G$.
For $j\ge1$ and $g_i,h_i\in G$ ($1\le i\le j$), tensoring this identity
identifies the compression of $\bigotimes_{i=1}^j\left(U_{g_i}W_{h_i}\right)$
to $\E^{\otimes j}$ with
\[
 \bigotimes_{i=1}^j
 \left(\id_{\left\{g_i=h_i\right\}}
       \restr{P\pi\left(g_i\right)}{\V}\right).
\]
If all $g_i$ lie in $H$, or all $h_i$ lie in $H$, this is the identity
when every $g_i=h_i=e$ and is zero otherwise, by \eqref{eq:zero}.
These are precisely the products of the corresponding trace coefficients.
Taking expectations in any state supported on $\E^{\otimes j}$ proves
\eqref{eq:indep} for group tensors; taking all $h_i=e$ or all $g_i=e$
also gives the marginal identities there. By linearity and separate
normality, all three identities extend to the stated von Neumann algebras.
\end{proof}

\subsection{Cancelling finitely many coefficients without increasing the tail}

Compressions of finite operator tuples and uniform approximations to
operator powers are studied in
\cite[Propositions~5.6--5.7 and Theorem~6.7 of the preprint]{MT}.
Here we require an infinite-dimensional subspace of the fixed space
$L^2\left(Y,\nu\right)$ and a weighted summable bound on the largest
operator norm among its compressions on each word sphere. The construction
below cancels finite sets of coefficients by changing phases without
altering the summable bound for the remaining coefficients. The weight
$\left(k+1\right)^2$ for length $k\ge1$ accounts for two dual Haagerup
estimates in Lemma~\ref{lem:fourier}.

\begin{lemma}\label{lem:thin}
For every $\eta>0$ there is an infinite-dimensional closed subspace
$\V\subseteq L^2\left(Y,\nu\right)$ whose orthogonal projection $P:\KK\to\V$ satisfies
\begin{equation}\label{eq:thin}
 \sum_{k\ge1}\left(k+1\right)^2
   \max_{\left\lvert g\right\rvert=k}\norm{\restr{P\pi\left(g\right)}{\V}}\le\eta .
\end{equation}
\end{lemma}
\begin{proof}
Choose disjoint cylinders $C_i$ of positive measure inside $Y$, for
instance $C_i=\left[a^6b a^i b\right]$ for $i\ge1$. We will choose functions
$h_i$ depending on finitely many letters and satisfying
$\left\lvert h_i\right\rvert=\nu\left(C_i\right)^{-1/2}\id_{C_i}$. Their disjoint supports make them orthonormal.
For any choice of phases, \eqref{eq:boundary} gives
\begin{equation}\label{eq:env}
 \left\lvert\ip{h_i}{\pi\left(g\right)h_j}\right\rvert
 \le\dfrac{f_{\left\lvert g\right\rvert}}{\sqrt{\nu\left(C_i\right)\nu\left(C_j\right)}} .
\end{equation}
The weighted series $\sum_{k\ge1}\left(k+1\right)^2 f_k$ converges, and the coefficient
bound does not depend on how many letters determine the phases.

At step $j\ge1$, suppose the $h_i$ have been chosen for $i<j$. We aim to arrange
\begin{equation}\label{eq:b}
 b_{jj}+2\sum_{i<j} b_{ij}<\eta\,2^{-j},\qquad
 b_{ij}=\sum_{k\ge1}\left(k+1\right)^2
           \max_{\left\lvert g\right\rvert=k}\left\lvert\ip{h_i}{\pi\left(g\right)h_j}\right\rvert.
\end{equation}
Choose an integer $K\ge1$ so that \eqref{eq:env} gives the required strict
bound on the tails for $k>K$. Increase $K$ so that the first $K$
letters determine the previously chosen $h_i$ and membership in $C_j$.
It remains to cancel every coefficient in \eqref{eq:b} up to this cutoff.

Let $\mathcal F_n=\sigma\left(x_1,\ldots,x_n\right)$ for $n\ge1$.
For each letter, label its $q$ allowed successors bijectively with the
$q$th roots of unity. Let $Z_n\left(x\right)$ be the label of the transition
from $x_{n-1}$ to $x_n$ for $n\ge2$. Then
\[
 \left\lvert Z_n\right\rvert=1,\qquad
 \EE_\nu\left[Z_n\;\middle\vert\;\mathcal F_{n-1}\right]=0 .
\]
To cancel diagonal coefficients, we let the phase depth depend on the
initial prefix. This will separate the phase indices under every nontrivial
translate of length at most $K$.
Assign to each reduced prefix $u$ of length $K$ an integer $N\left(u\right)>4K$,
with any two assigned integers differing by more than $2K$. Writing
$u\left(x\right)$ for the prefix of length $K$, define
\[
 h_j\left(x\right)=\dfrac{\id_{C_j}\left(x\right)}{\sqrt{\nu\left(C_j\right)}}\,Z_{N\left(u\left(x\right)\right)}\left(x\right).
\]
Only finitely many indices are used, so $h_j$ is again a cylinder function.

Fix $g\in G$ with $1\le \left\lvert g\right\rvert\le K$.
For $x\in X$, write $y=g^{-1}x$. On any cylinder of
length $2K$ in $x$, the prefixes $u\left(x\right),u\left(y\right)$, the weight in
\eqref{eq:boundary} and the shift $d=\left\lvert g\right\rvert-2c\left(g,x\right)$ are fixed.
After cancellation, $y$ is obtained by removing $c\left(g,x\right)$ letters
and adding $\left\lvert g\right\rvert-c\left(g,x\right)$ letters. Consequently
\[
 Z_{N\left(u\left(y\right)\right)}\left(y\right)=Z_{N\left(u\left(y\right)\right)-d}\left(x\right),\qquad N\left(u\left(y\right)\right)-d>3K .
\]
This index differs from $N\left(u\left(x\right)\right)$. If the prefixes differ, this
follows from the spacing of the assigned integers. If they agree, we must exclude $d=0$, which would give a reduced factorization
$g=g_1g_2$ with $\left\lvert g_1\right\rvert=\left\lvert g_2\right\rvert=\left\lvert g\right\rvert/2$ and a common tail $z\in X$
such that $x=g_1z$ and $y=g_2^{-1}z$ are reduced concatenations.
Since $g_1\ne g_2^{-1}$, the prefixes would differ.

Fix a cylinder $C$ of length $2K$. On $C$, the phase indices
$n=N\left(u\left(x\right)\right)$ and
$m=N\left(u\left(y\right)\right)-d$ are distinct fixed integers greater than $2K$.
Conditioning on the letters preceding the last phase index in each integrand gives
\[
 \EE_\nu\left[\id_C\overline{Z_n}Z_m\;\middle\vert\;
                 \mathcal F_{\max\left\{n,m\right\}-1}\right]=0,
 \qquad
 \EE_\nu\left[\id_C Z_m\;\middle\vert\;\mathcal F_{m-1}\right]=0 .
\]
On $C$, the diagonal integrand is a constant multiple of
$\overline{Z_n}Z_m$, whereas for $i<j$ the off-diagonal integrand is a constant multiple of
$Z_m$. Summing over these cylinders gives
\[
 \ip{h_i}{\pi\left(g\right)h_j}=0
 \qquad\left(1\le i\le j,\quad 1\le\left\lvert g\right\rvert\le K\right).
\]
Thus only the previously bounded tails contribute to \eqref{eq:b}.
Inversion gives $b_{ji}=b_{ij}$. Set
$\V=\overline{\Span\left\{h_i:i\ge1\right\}}$ and let $P$ be the orthogonal projection onto this subspace.
The norm of a compression to $\V$ is bounded by the sum of the
absolute values of its matrix entries in this basis. The left side of
\eqref{eq:thin} is therefore at most $\sum_{i,j} b_{ij}\le\eta$.
\end{proof}

\subsection{The estimate for joint measurements on several copies}

The factorization below combines Lemma~\ref{lem:thin} with tensor products
and trace duality applied to Haagerup's sphere inequality. For an effect,
the trace $L^1$ norm equals its trace probability. The resulting bound is therefore relative to this probability,
even for rare outcomes.

Fix $\eta>0$ and choose $\V$ and its projection $P$ as in
Lemma~\ref{lem:thin}. Put $\E=\delta_e\otimes\V$ and fix an integer $j\ge1$.
For $x\in\M_j$ or $x\in\N_j$, write
$\norm x_p=\tau\left(\left\lvert x\right\rvert^p\right)^{1/p}$ for $1\le p<\infty$, where
$\tau=\tau_{A,j}$ or $\tau=\tau_{B,j}$, respectively.
This convention applies throughout for every integer $j\ge1$.
Unsubscripted norms are operator norms for operators and Hilbert space norms for vectors.
For $\mathbf g=\left(g_1,\ldots,g_j\right)\in G^j$ put
$U_{\mathbf g}=\bigotimes_{i=1}^j U_{g_i}$ and use the analogous notation
for $W_{\mathbf g}$ and $\lambda_{\mathbf g}$. Denote the identity tuple by
$\mathbf e$. We use the same operator notation for tuples of any positive
length. Put $\kappa_k=\max_{\left\lvert g\right\rvert=k}\norm{\restr{P\pi\left(g\right)}{\V}}$ for $k\ge0$.
For a state $\varphi$ supported on $\E^{\otimes j}$ set
$\phi\left(\mathbf g\right)=\varphi\left(U_{\mathbf g}W_{\mathbf g}\right)$.
For $\mathbf g,\mathbf h\in G^j$ the fiber compression gives
\begin{equation}
 \varphi\left(U_{\mathbf g}W_{\mathbf h}\right)
   =\id_{\left\{\mathbf g=\mathbf h\right\}}\phi\left(\mathbf g\right),\qquad
 \left\lvert\phi\left(\mathbf g\right)\right\rvert\le\prod_{i=1}^j\kappa_{\left\lvert g_i\right\rvert},\qquad
 \kappa_0=1 .\label{eq:coeff}
\end{equation}
For $\mathbf g=\mathbf h$ the compression is the tensor product
of the individual compressions. Lemma~\ref{lem:wandering} supplies
the full trace marginals and \eqref{eq:indep} for this $\varphi$.

The following estimate also applies to non-self-adjoint arguments, since the matrix
realization in Section~\ref{sec:transfer} multiplies observables on the left
and right by different matrices.

\begin{lemma}[Trace $L^1$ factorization of the covariance]\label{lem:fourier}
For every such $\varphi$ there are real-linear maps
$\mathsf U$ on $\M_j$ and $\mathsf V$ on $\N_j$ into a complex Hilbert
space such that for all $x\in\M_j$, $y\in\N_j$,
\begin{gather}
 \varphi\left(xy\right)-\tau_{A,j}\left(x\right)\tau_{B,j}\left(y\right)
     =\ip{\mathsf U\left(x\right)}{\mathsf V\left(y\right)},\label{eq:fac}\\
 \norm{\mathsf U\left(x\right)}\le\sqrt{s_j}\,\norm x_1,\qquad
 \norm{\mathsf V\left(y\right)}\le\sqrt{s_j}\,\norm y_1,\qquad
 s_j=\left(1+\eta\right)^j-1 .\label{eq:cost}
\end{gather}
\end{lemma}
\begin{proof}
For a nonempty finite tuple $\mathbf k=\left(k_1,\ldots,k_\ell\right)$ of nonnegative integers, put
$S_{\mathbf k}=\left\{\mathbf g\in G^\ell:\left\lvert g_i\right\rvert=k_i\text{ for }1\le i\le\ell\right\}$.
For tuples of length $j$ and complex coefficients $c_{\mathbf g}$, we use the
product version of Haagerup's sphere inequality
\cite[Lemma~1.4]{Haag},
\begin{equation}\label{eq:haag}
 \left\lVert\sum_{\mathbf g\in S_{\mathbf k}}c_{\mathbf g}
                       \lambda_{\mathbf g}\right\rVert
 \le\left(\prod_{i=1}^j\left(k_i+1\right)\right)
       \left(\sum_{\mathbf g\in S_{\mathbf k}}\left\lvert c_{\mathbf g}\right\rvert^2\right)^{1/2}.
\end{equation}
To prove the product estimate, for $j\ge2$ put $\mathbf k'=\left(k_2,\ldots,k_j\right)$ and write the sum as
\[
 F=\sum_{\left\lvert g\right\rvert=k_1}\lambda_g\otimes A_g,\qquad
 A_g=\sum_{\mathbf h\in S_{\mathbf k'}}c_{\left(g,\mathbf h\right)}\lambda_{\mathbf h}.
\]
For $v=\left(v_z\right)_{z\in G}\in\ell^2\left(G,\ell^2\left(G^{j-1}\right)\right)$,
\[
 \norm{\left(Fv\right)_z}\le\sum_{\left\lvert g\right\rvert=k_1}\norm{A_g}\,\norm{v_{g^{-1}z}} .
\]
Applying the scalar sphere inequality to the coefficients $\norm{A_g}$
and the scalar sequence $\left(\norm{v_z}\right)_z$ gives
$\norm F\le\left(k_1+1\right)\left(\sum_{\left\lvert g\right\rvert=k_1}\norm{A_g}^2\right)^{1/2}$. Induction on the
remaining coordinates then proves \eqref{eq:haag}.

Put $\widehat x\left(\mathbf g\right)=\tau_{A,j}\left(U_{\mathbf g}^*x\right)$ and
$\widehat y\left(\mathbf g\right)=\tau_{B,j}\left(W_{\mathbf g}^*y\right)$. Since the
local representations are multiples of the regular representation,
\eqref{eq:haag} holds with $U_{\mathbf g}$ or $W_{\mathbf g}$ in place of $\lambda_{\mathbf g}$. For
$z=\sum_{\mathbf g\in S_{\mathbf k}}c_{\mathbf g}U_{\mathbf g}$ we have
\[
 \left\lvert\sum_{\mathbf g\in S_{\mathbf k}}\overline{c_{\mathbf g}}\,
             \widehat x\left(\mathbf g\right)\right\rvert
 =\left\lvert\tau_{A,j}\left(z^*x\right)\right\rvert\le\norm z\norm x_1 .
\]
Taking the supremum over coefficient vectors of Euclidean norm one gives
\begin{equation}\label{eq:dual}
 \left(\sum_{\mathbf g\in S_{\mathbf k}}
                   \left\lvert\widehat x\left(\mathbf g\right)\right\rvert^2\right)^{1/2}
 \le\left(\prod_{i=1}^j\left(k_i+1\right)\right)\norm x_1 ,
\end{equation}
and likewise for $y$.

By \eqref{eq:coeff} the left side of \eqref{eq:fac} equals
\[
 \sum_{\mathbf g\ne\mathbf e}
       \phi\left(\mathbf g\right)\widehat x\left(\mathbf g\right)\widehat y\left(\mathbf g\right).
\]
This is immediate for group polynomials. The series converges
absolutely by Cauchy--Schwarz, and the tracial marginals give
$\left\lvert\varphi\left(xy\right)\right\rvert\le\norm x_2\norm y_2$, so trace $L^2$ approximation
proves the formula in general. On the index set
$G^j\setminus\left\{\mathbf e\right\}$ define the sequences
\begin{align*}
 \mathsf U\left(x\right)_{\mathbf g}
   &=\sqrt{\left\lvert\phi\left(\mathbf g\right)\right\rvert}\,\overline{\widehat x\left(\mathbf g\right)},\\
 \mathsf V\left(y\right)_{\mathbf g}
   &=\sqrt{\left\lvert\phi\left(\mathbf g\right)\right\rvert}\,\operatorname{ph}\left(\phi\left(\mathbf g\right)\right)\widehat y\left(\mathbf g\right),
\end{align*}
where $\operatorname{ph}\left(z\right)=z/\left\lvert z\right\rvert$ for $z\ne0$ and
$\operatorname{ph}\left(0\right)=0$. Their $\ell^2$ inner product equals the preceding
series. Grouping the coefficients by their length tuple
$\mathbf k\in\left\{0,1,\ldots\right\}^j$, we obtain from \eqref{eq:dual} and
\eqref{eq:thin}
\[
 \norm{\mathsf U\left(x\right)}^2
 \le\norm x_1^2\sum_{\mathbf k\ne\mathbf0}
                 \prod_{i=1}^j\left[\left(k_i+1\right)^2\kappa_{k_i}\right]
 =\norm x_1^2\left[\left(\sum_{k\ge0}\left(k+1\right)^2\kappa_k\right)^j-1\right]
 \le s_j\norm x_1^2 .
\]
The same computation applies to $\mathsf V\left(y\right)$.
\end{proof}

\section{Transferring Bell locality with fixed marginals}\label{sec:transfer}

We work with the subgroup factors $\M_0,\N_0$ of Section~\ref{sec:compression}.
For positive integers $d_A,d_B$, let $\sigma$ be a density matrix on $\C^{d_A}\otimes\C^{d_B}$ with
marginals $\sigma_A,\sigma_B$. Embed $M_{d_A},M_{d_B}$ unitally in
$\M_0,\N_0$, respectively, using partitions of the identity into equivalent
projections. The joint embedding is faithful by simplicity; we identify matrices
with their images. A state's \emph{matrix restriction} is
its restriction to this joint algebra or one of its tensor powers.
Let $Q_A:\M\to M_{d_A}$ and $Q_B:\N\to M_{d_B}$ be the trace-preserving
conditional expectations. For $x\in\M$, $y\in\N$ put
\begin{equation}\label{eq:marg}
 \alpha\left(x\right)=\Tr\left(\sigma_A Q_A\left[x\right]\right)=d_A\tau_A\left(\sigma_A x\right),\qquad
 \beta\left(y\right)=\Tr\left(\sigma_B Q_B\left[y\right]\right)=d_B\tau_B\left(\sigma_B y\right).
\end{equation}
When the matrix marginals are maximally mixed, these states are the normalized traces on the full factors.
The subscript $j$ on $\alpha,\beta,Q_A,Q_B$ denotes their normal $j$th tensor powers.
To control additional measurements while preserving the marginals, set
\begin{equation}\label{eq:reset}
 \sigma_t=\left(1-t\right)\sigma+t\,\sigma_A\otimes\sigma_B,\qquad 0<t<1.
\end{equation}

\begin{theorem}[Transfer with fixed marginals]\label{th:transfer}
Given $\sigma$ and an integer $m\ge1$, there is
$t_0\in\left(0,1\right)$ such that for every $0<t<t_0$ there is an infinite-dimensional
closed subspace $\D\subseteq\HH$ whose unit vectors give wild pure states.
For every $j\ge1$, every state $\omega$ supported on $\D^{\otimes j}$
has full marginals $\alpha_j,\beta_j$ and matrix restriction
$\sigma_t^{\otimes j}$. For $1\le j\le m$, fix either rule $s$.
Every state $\omega$ supported on $\D^{\otimes j}$ is local under $s$
with the full factors available if and only if $\sigma^{\otimes j}$
is local under $s$. In the nonlocal case, one experiment witnesses a
strict violation for all such $\omega$.
\end{theorem}

The exact matrix restriction is $\sigma_t^{\otimes j}$. The locality
criterion uses the original $\sigma^{\otimes j}$ even for measurements outside the
matrix algebras. If a finite list of
strict matrix witnesses is prescribed at powers through $m$, $t_0$ can
be decreased so that each witness persists for all supported preparations
at its power. Once $t$ is chosen, the subspace is common to all tests.
Trace $L^1$ estimates bound the covariance error relative to the
marginals. For $1\le j\le m$, the all-product term of weight $t^j$ in
$\sigma_t^{\otimes j}$ absorbs this error. We then use an exterior-square identity
to construct an exact local model for the corrected product term at every
positive success probability.

\subsection{An error bound relative to the marginals}

For $j\ge1$ and a density matrix $\rho$ with the same marginals as $\sigma$, define
\begin{equation}\label{eq:R}
 R_{\rho,j}\left(x,y\right)=\Tr\left(\rho^{\otimes j}
   \left(Q_{A,j}\left[x\right]\otimes Q_{B,j}\left[y\right]\right)\right),\qquad x\in\M_j,\quad y\in\N_j.
\end{equation}
\begin{prop}[Realization with covariance control]\label{prop:lift}
For every such $\rho$, every integer $m\ge1$ and every $\delta>0$, there is an
infinite-dimensional closed subspace $\D\subseteq\HH$ such that for each
$j\ge1$ and each state $\omega$ supported on $\D^{\otimes j}$ the
following properties hold.
\begin{enumerate}
\item The full marginals are $\alpha_j,\beta_j$ and the matrix
restriction is $\rho^{\otimes j}$.
\item If $j\le m$, there are real-linear maps $\mathsf F,\mathsf G$
on the self-adjoint parts of $\M_j,\N_j$ into a common real Hilbert
space such that
\begin{gather}
 \hspace{-\leftmargin}\omega\left(xy\right)-R_{\rho,j}\left(x,y\right)=\ip{\mathsf F\left(x\right)}{\mathsf G\left(y\right)}
     \qquad\left(x=x^*,\,y=y^*\right),\label{eq:realerr}\\
 \hspace{-\leftmargin}\norm{\mathsf F\left(x\right)}\le\sqrt\delta\,\alpha_j\left(x\right),\quad
 \norm{\mathsf G\left(y\right)}\le\sqrt\delta\,\beta_j\left(y\right)
     \qquad\left(x,y\ge0\right).\label{eq:errcost}
\end{gather}
\end{enumerate}
\end{prop}
\begin{proof}
\emph{The standard square-root realization.}
Choose $\E=\delta_e\otimes\V$ by Lemma~\ref{lem:thin} with $\eta>0$
to be fixed below. Since every unit vector in $\E$ induces the
normalized matrix trace by \eqref{eq:indep}, $T=\sqrt{d_A d_B}\,\rho^{1/2}$
acts isometrically on $\E$. Set $\D=T\E$. Fix $j\ge1$, put
$T_j=T^{\otimes j}$ and let $D$ be a density operator with range in
$\D^{\otimes j}$, inducing the state $\omega$. Pull $D$ back along the isometry
$V_j=\restr{T_j}{\E^{\otimes j}}$ onto $\D^{\otimes j}$. The density
operator $V_j^*DV_j$, extended by zero, induces a state $\varphi$
supported on $\E^{\otimes j}$ with $\omega\left(z\right)=\varphi\left(T_j^*zT_j\right)$
for $z\in C^*\left(\M_j,\N_j\right)$.
For a matrix observable $z$, take both traces below in
$M_{d_A^j}\otimes M_{d_B^j}$. By \eqref{eq:indep},
\[
 \omega\left(z\right)=\left(d_A d_B\right)^{-j}\Tr\left(T_j^*zT_j\right)=\Tr\left(\rho^{\otimes j}z\right).
\]

\emph{Preserving the marginals and preparing the relative bound.}
To control the error for singular marginals, take a Schmidt decomposition of $T$ in
the tensor product of the matrix Hilbert spaces, each equipped with its
normalized trace inner product. Write $T=\sum_i c_i A_i B_i=\sum_i L_i R_i$ with $c_i>0$,
both families $\left(A_i\right),\left(B_i\right)$ orthonormal, $L_i=\sqrt{c_i}A_i$ and
$R_i=\sqrt{c_i}B_i$. Orthogonality gives
\[
 \sum_i c_i^2 A_i A_i^*=\left(\operatorname{id}\otimes\tr_{d_B}\right)\left(TT^*\right)
 =d_A\sigma_A .
\]
Thus, with $c=\min_i c_i>0$,
\[
 \sum_i L_i L_i^*=\sum_i c_i A_i A_i^*
   \le c^{-1}d_A\sigma_A,\qquad
 \sum_i R_i R_i^*\le c^{-1}d_B\sigma_B .
\]
For length-$j$ strings $u,v$ of Schmidt indices, write $L_u=\bigotimes_{k=1}^j L_{u_k}$
and similarly for $R_u$. For $x\in\M_j$, $y\in\N_j$, set $x_{uv}=L_u^*xL_v$, $y_{uv}=R_u^*yR_v$.
Expanding $T_j$ gives
\begin{equation}\label{eq:expand}
 \omega\left(xy\right)=\sum_{u,v}\varphi\left(x_{uv}y_{uv}\right),\qquad
 R_{\rho,j}\left(x,y\right)=\sum_{u,v}\tau_{A,j}\left(x_{uv}\right)\tau_{B,j}\left(y_{uv}\right).
\end{equation}
For the second identity, bimodularity and trace preservation allow us to
replace $x,y$ on the right by $Q_{A,j}\left[x\right],Q_{B,j}\left[y\right]$.
This reduces the identity to a matrix trace calculation. When $y=I$, each
$y_{uv}\in\N_0^{\bar\otimes j}$, so \eqref{eq:indep} gives
$\omega\left(x\right)=R_{\rho,j}\left(x,I\right)=\alpha_j\left(x\right)$. Interchanging the two sides gives $\omega\left(y\right)=\beta_j\left(y\right)$.

\emph{Bounding the error relative to the marginals.}
For $j\le m$, apply Lemma~\ref{lem:fourier} to $\varphi$ in
\eqref{eq:expand}. With $s_j=\left(1+\eta\right)^j-1$ and the maps $\mathsf U,\mathsf V$ of that lemma, set for
self-adjoint $x,y$
\[
 \mathsf F\left(x\right)=\bigoplus_{u,v}\mathsf U\left(x_{uv}\right),\qquad
 \mathsf G\left(y\right)=\bigoplus_{u,v}\mathsf V\left(y_{uv}\right).
\]
The difference in \eqref{eq:realerr} is real, so we equip the target space
with the real part of its inner product. For $x\ge0$, the tracial H\"older inequality gives
$\norm{x_{uv}}_1\le\norm{x^{1/2}L_u}_2\norm{x^{1/2}L_v}_2$, whence
\[
 \thickmuskip=2mu
 \norm{\mathsf F\left(x\right)}^2
 \le s_j\sum_{u,v}\norm{x_{uv}}_1^2
 \le s_j\left(\sum_u\tau_{A,j}\left(L_u^*xL_u\right)\right)^2
 = s_j\left[\tau_{A,j}\left(x\left(\sum_i L_iL_i^*\right)^{\otimes j}\right)\right]^2
 \le s_j c^{-2j}\alpha_j\left(x\right)^2 .
\]
The same estimate holds on Bob's side. Since $c$ depends only on $T$,
choose $\eta>0$ with $s_j c^{-2j}\le\delta$
for $1\le j\le m$.
\end{proof}

\subsection{A local model after conditioning}

We derive a relative covariance criterion on arbitrary unital $C^*$-algebras,
with bounds independent of the success probability. This complements the models
for specific states without hidden nonlocality in \cite{Hirsch}. In the next two lemmas we suppress
the setting labels in the outcome lists and the corresponding quantities.
Put $c_*=\operatorname{arsinh}\left(1\right)/\left(2\pi\right)$.

\begin{lemma}[A centered form of Krivine's construction]\label{lem:signs}
In a finite scenario, let each setting have a probability vector
$\left(p_i\right)_i$ on Alice's side or $\left(q_h\right)_h$ on Bob's, with associated vectors
$r_i,t_h$ in a common real Hilbert space. If
$\sum_i p_i r_i=\sum_h q_h t_h=0$ at all settings and
$\norm{r_i}^2,\norm{t_h}^2\le c_*$, the table
$p_i q_h\left(1+\ip{r_i}{t_h}\right)$ is local.
\end{lemma}
\begin{proof}
Apply Krivine's sine transformation
\cite[Lemme~1 in the proof of Th\'eor\`eme~2]{Krivine}
in tensor form \cite[Section~4.3 of the preprint]{AN}.
See also \cite[proof of Theorem~1.1 of the preprint]{NR} for the odd-power construction
and \cite{AGT} for binary correlations.
For each integer $\ell\ge0$, let $a_\ell>0$ satisfy
$a_\ell^2=\left(2\pi\right)^{2\ell+1}/\left(2\ell+1\right)!$. Take
\[
 \bigoplus_{\ell\ge0}a_\ell r_i^{\otimes\left(2\ell+1\right)},\qquad
 \bigoplus_{\ell\ge0}\left(-1\right)^\ell a_\ell t_h^{\otimes\left(2\ell+1\right)} .
\]
The squared norms are bounded by $\sinh\left(2\pi c_*\right)=1$. Add components
along two new orthogonal axes, one per party, to obtain unit vectors
while preserving the cross inner products $\sin\left(2\pi\ip{r_i}{t_h}\right)$.
Take the signs $Z_i,Z'_h$ of the inner products with one standard
Gaussian vector in the span of the unit vectors for all settings.
The signs are unbiased, and the probability that a pair disagrees is the angle
between the corresponding unit vectors divided by $\pi$. Since $2\pi c_*<\pi/2$, this gives
\[
 \EE\left[Z_i Z'_h\right]=\dfrac{2}{\pi}\arcsin\left(\sin\left(2\pi\ip{r_i}{t_h}\right)\right)=4\ip{r_i}{t_h}.
\]
To normalize each list, use the responses
\[
 p_i\left(1+\dfrac{Z_i-\sum_k p_k Z_k}{2}\right),\qquad
 q_h\left(1+\dfrac{Z'_h-\sum_l q_l Z'_l}{2}\right).
\]
They are nonnegative and sum to one. By centering,
$\sum_k p_k\EE\left[Z_k Z'_h\right]=4\ip{\sum_k p_k r_k}{t_h}=0$,
and similarly on Bob's side. Averaging the product of these responses therefore gives the asserted table.
\end{proof}

\begin{lemma}[Locality under arbitrary local filtering]\label{lem:filter}
Let $\alpha,\beta$ be states on two unital $C^*$-algebras and let
$\mathsf F,\mathsf G$ be real-linear maps on their respective
self-adjoint parts into a real Hilbert space $K$. Suppose
$\norm{\mathsf F\left(a\right)}\le\sqrt\kappa\,\alpha\left(a\right)$ and
$\norm{\mathsf G\left(b\right)}\le\sqrt\kappa\,\beta\left(b\right)$ for $a,b\ge0$, where
$0\le\kappa\le1/32$. Put
$B_0\left(a,b\right)=\alpha\left(a\right)\beta\left(b\right)+\ip{\mathsf F\left(a\right)}{\mathsf G\left(b\right)}$
for self-adjoint $a,b$.
In a finite scenario, take positive lists $\left(a_i\right)_i,\left(b_h\right)_h$ with
setting-independent totals $A\le I$, $B\le I$ on the respective sides.
If $B_0\left(A,B\right)>0$, the table $B_0\left(a_i,b_h\right)/B_0\left(A,B\right)$ is local.
\end{lemma}
\begin{proof}
For $a,b\ge0$ we have
$\left\lvert B_0\left(a,b\right)-\alpha\left(a\right)\beta\left(b\right)\right\rvert\le\kappa\alpha\left(a\right)\beta\left(b\right)$,
so $\alpha\left(A\right),\beta\left(B\right)>0$. Retain the original totals and use only indices
$i,h$ for which $\alpha\left(a_i\right)>0$ and $\beta\left(b_h\right)>0$, respectively. The omitted
effects have zero images under the corresponding maps, so their
outcomes can be restored with zero probability. Define vectors $u_i,v_h\in\R\oplus K$
and scalar weights $\lambda_i,\gamma_h$ by
\[
 u_i=\left(1,\dfrac{\mathsf F\left(a_i\right)}{\alpha\left(a_i\right)}\right),\quad
 v_h=\left(1,\dfrac{\mathsf G\left(b_h\right)}{\beta\left(b_h\right)}\right),\quad
 \lambda_i=\dfrac{\alpha\left(a_i\right)}{\alpha\left(A\right)},\quad \gamma_h=\dfrac{\beta\left(b_h\right)}{\beta\left(B\right)}.
\]
The means $U=\sum_i\lambda_i u_i=\left(1,\mathsf F\left(A\right)/\alpha\left(A\right)\right)$
and $V=\sum_h\gamma_h v_h=\left(1,\mathsf G\left(B\right)/\beta\left(B\right)\right)$ are independent of the settings. All inner products among these vectors and means
lie in $\left[1-\kappa,1+\kappa\right]$. The conditioned marginals are
$p_i=\lambda_i\ip{u_i}V/\ip UV$ and $q_h=\gamma_h\ip U{v_h}/\ip UV$.
For $u,v\in\R\oplus K$, write $u\wedge v=\left(u\otimes v-v\otimes u\right)/\sqrt2$.
The determinant identity for the exterior square yields
\begin{equation}\label{eq:wedge}
 \dfrac{B_0\left(a_i,b_h\right)}{B_0\left(A,B\right)p_i q_h}-1
 =\dfrac{\ip{u_i}{v_h}\ip UV-\ip{u_i}V\ip U{v_h}}
         {\ip{u_i}V\ip U{v_h}}
 =\left\langle\dfrac{u_i\wedge U}{\ip{u_i}V},
               \dfrac{v_h\wedge V}{\ip U{v_h}}\right\rangle .
\end{equation}
The two families are centered with respect to $p_i,q_h$: their weighted sums
are $U\wedge U/\ip UV$ and $V\wedge V/\ip UV$. By the same identity,
\[
 \dfrac{\norm{u_i\wedge U}^2}{\ip{u_i}V^2}
 =\dfrac{\norm{u_i}^2\norm U^2-\ip{u_i}U^2}{\ip{u_i}V^2}
 \le\dfrac{\left(1+\kappa\right)^2-\left(1-\kappa\right)^2}{\left(1-\kappa\right)^2}\le\dfrac{128}{961}<c_* .
\]
The same bound holds on Bob's side. Lemma~\ref{lem:signs} therefore applies
regardless of the success probability, without requiring a state extension of $B_0$.
\end{proof}

\begin{proof}[Proof of Corollary~\ref{cor:filtered-local}]
Fix an integer $m\ge1$ and set $\eta=\left(33/32\right)^{1/m}-1$.
Choose $\V$ by Lemma~\ref{lem:thin} and put $\E=\delta_e\otimes\V$.
Fix $j\ge1$ and a state $\varphi$ supported on
$\E^{\otimes j}$. Lemma~\ref{lem:wandering} gives its full trace marginals.
For $j\le m$, restrict the maps $\mathsf U,\mathsf V$ of Lemma~\ref{lem:fourier}
to the self-adjoint parts of $\M_j,\N_j$ and give their target the real inner
product $\left(u,v\right)_{\R}=\Rea\ip uv$. Commutation makes the covariance in
\eqref{eq:fac} real on these parts. For $a\in\M_j$, $b\in\N_j$ positive,
their trace $L^1$ norms equal their respective traces, so \eqref{eq:cost} gives
\[
 \norm{\mathsf U\left(a\right)}\le\sqrt{s_j}\,\tau_{A,j}\left(a\right),\qquad
 \norm{\mathsf V\left(b\right)}\le\sqrt{s_j}\,\tau_{B,j}\left(b\right),\qquad
 s_j=\left(1+\eta\right)^j-1\le1/32 .
\]
Thus Lemma~\ref{lem:filter} applies with $\left(\alpha,\beta,\kappa\right)=\left(\tau_{A,j},\tau_{B,j},s_j\right)$
and $B_0\left(a,b\right)=\varphi\left(ab\right)$, giving locality for every pair of filter totals
$A,B$ with $\varphi\left(AB\right)>0$.

Section~\ref{sec:pair} shows that the vector states on the two joint
algebras are pure by irreducibility and wild because the local
weak closures in their cyclic representation are of type $\mathrm{II}_1$. At $j=1$, take the identity
filters. Each self-adjoint contraction $c$ on either side is the binary
observable of the POVM $\left(\left(I+c\right)/2,\left(I-c\right)/2\right)$, so locality gives the classical CHSH bound.
The four identity observables attain it, so the ordinary one-copy CHSH
supremum is $2$, or one in the normalization of \cite[Eq.~(36)]{Schmidt}.
\end{proof}

\subsection{Absorbing the error in the product component}
\begin{proof}[Proof of Theorem~\ref{th:transfer}]
\emph{Retaining the strict matrix witnesses.}
For each integer $1\le j\le m$ and each rule admitting a violation on
$\sigma^{\otimes j}$, fix a strict witness. Include any further prescribed
finite list of strict witnesses at powers through $m$. By continuity
and positivity of their original success probabilities, choose
$t_0\in\left(0,1\right)$ so that all these witnesses remain well defined and strict on
$\sigma_t^{\otimes j}$ whenever $0<t<t_0$, at their respective powers.

Fix $0<t<t_0$ and apply Proposition~\ref{prop:lift} with
$\rho=\sigma_t$ and $\delta=t^m/32$. It gives an infinite-dimensional
closed subspace $\D$ with the asserted full marginals and matrix
restrictions at every power. Each chosen matrix witness has the same
value on every state supported on the corresponding power of $\D$.
This proves all the nonlocality assertions. The subspace is fixed
before any subsequent choice of experiment or supported state.

\emph{Reserving a product component for the covariance error.}
Fix $1\le j\le m$ and a rule $s$ for which $\sigma^{\otimes j}$ is
local, and let $\omega$ be any state supported on $\D^{\otimes j}$.
Put $R=R_{\sigma_t,j}$ and $\mu=t^j$, and take the maps
$\mathsf F,\mathsf G$ supplied for this $\omega$ by
Proposition~\ref{prop:lift}.
All lower powers of $\sigma$ are local under $s$, since extra copies
can be discarded. Evaluating local effects in product ancillary states
pulls any test back to a test on the original state, with the same rule.
Thus product ancillas preserve locality. Mixtures preserve locality as well:
conditioning reweights the components by their success probabilities,
independently of the settings. This also proves stability under
separable ancillas.

In the expansion of $\sigma_t^{\otimes j}$, every term except the
all-product term is a power $\sigma^{\otimes k}$ with $1\le k\le j$
and product ancillas, up to a permutation of the copies and multiplication by a positive weight.
Consequently we can write
\[
 \sigma_t^{\otimes j}=\left(1-\mu\right)\chi_j+
       \mu\,\sigma_A^{\otimes j}\otimes\sigma_B^{\otimes j},
\]
where $\chi_j$ is a density matrix local under $s$. For
$a\in\M_j$ and $b\in\N_j$, define
\[
 R'\left(a,b\right)=\Tr\left(\chi_j
           \left(Q_{A,j}\left[a\right]\otimes Q_{B,j}\left[b\right]\right)\right).
\]
The matrix form $R$ therefore satisfies
$R\left(a,b\right)=\left(1-\mu\right)R'\left(a,b\right)+\mu\alpha_j\left(a\right)\beta_j\left(b\right)$.
Combining this identity with \eqref{eq:realerr} gives, for self-adjoint
$a\in\M_j$, $b\in\N_j$,
\begin{equation}\label{eq:absorb}
 \omega\left(ab\right)=\left(1-\mu\right)R'\left(a,b\right)+\mu\left(\alpha_j\left(a\right)\beta_j\left(b\right)+
       \left\langle\dfrac{\mathsf F\left(a\right)}{\sqrt\mu},
                    \dfrac{\mathsf G\left(b\right)}{\sqrt\mu}\right\rangle\right).
\end{equation}
Write $B_0\left(a,b\right)$ for the expression in parentheses and put
$\kappa=\delta/\mu=t^{m-j}/32\le1/32$. For positive $a,b$,
\eqref{eq:errcost} gives
\[
 B_0\left(a,b\right)\ge\left(1-\kappa\right)\alpha_j\left(a\right)\beta_j\left(b\right)\ge0,
 \qquad
 \left\lVert\dfrac{\mathsf F\left(a\right)}{\sqrt\mu}\right\rVert
       \le\sqrt\kappa\,\alpha_j\left(a\right),\quad
 \left\lVert\dfrac{\mathsf G\left(b\right)}{\sqrt\mu}\right\rVert
       \le\sqrt\kappa\,\beta_j\left(b\right).
\]

\emph{Conditioning the two local components.}
Take any finite experiment on $\omega$ under rule $s$, with positive
lists in $\M_j,\N_j$, setting-independent totals $A,B$ as in
\eqref{eq:totals}, and $P=\omega\left(AB\right)>0$. If $R'\left(A,B\right)>0$, applying the
unital maps $Q_{A,j},Q_{B,j}$ to the two lists gives a test on $\chi_j$
under the same rule, so its conditional table is local.
If $B_0\left(A,B\right)>0$, Lemma~\ref{lem:filter} applies to the scaled maps
$\mathsf F/\sqrt\mu,\mathsf G/\sqrt\mu$ and gives a local table for
this component as well.

Both forms are nonnegative on positive pairs, and \eqref{eq:absorb}
evaluated at $A,B$ shows that
\[
 \dfrac{\left(1-\mu\right)R'\left(A,B\right)}{P},\qquad
 \dfrac{\mu B_0\left(A,B\right)}{P}
\]
are nonnegative weights summing to one. They do not depend on the
settings. A component with zero weight vanishes entrywise, since its
nonnegative entries sum to zero at every setting pair.
Equation~\eqref{eq:absorb} thus expresses the reported table as a
convex combination of the local conditional tables corresponding to the nonzero
weights. Every experiment under $s$ is therefore local, as required.
\end{proof}

\section{Prescribing the first violation}\label{sec:powers}

We first construct matrix states that remain local under filtering
through any prescribed finite number of copies. Violations at larger copy numbers
provide two block sizes, while a label accessible to Alice separates the
ordinary and filtered orders. Theorem~\ref{th:transfer} then realizes
the resulting prescription in the fixed representation.
Throughout this section, a zeroth tensor power denotes the scalar $1$.

\subsection{Locality after filtering on several copies}

For visibility $0\le v\le1$, put $\rho_v=\left(1-v\right)I_4/4+vP_2$.
To delay a violation for arbitrarily many copies, the pairing argument below
requires only one $v>1/3$ for which $\rho_v$ is Bell local under filtering. For example,
$v=9/25$ works by \cite[Theorem~1]{Hirsch}. To obtain the stated copy bounds,
we use $v=1/2$ and construct a model for Bob's conditional states
after each fixed filter on Alice's side.

A finite family of lists $\left(S_{\cidx{i}{x}}\right)_i$ of positive matrices of the same size has a
\emph{common positive decomposition} if
\begin{equation}\label{eq:decomp}
 S_{\cidx{i}{x}}=\sum_\lambda r\left(i\middle\vert x,\lambda\right)H_\lambda,\qquad H_\lambda\ge0,
 \qquad \sum_i r\left(i\middle\vert x,\lambda\right)=1,\quad r\left(i\middle\vert x,\lambda\right)\ge0
\end{equation}
with finitely many $H_\lambda$ independent of $x$. For a bipartite
matrix state $\zeta$ and Alice's POVMs $\left(E_{\cidx{i}{x}}\right)_i$, such a decomposition is a
\emph{local hidden-state} (LHS) model if
$S_{\cidx{i}{x}}=\Tr_A\left(\left(E_{\cidx{i}{x}}\otimes I\right)\zeta\right)$, where $\Tr_A$ is the ordinary partial trace over Alice.
If such a model exists for every finite family of POVMs, we say that $\zeta$ is
\emph{unsteerable from Alice to Bob for finite POVMs}.

\begin{prop}[Unsteerability after Alice's filter]\label{prop:half}
For $0\le v\le1$ and a nonzero contraction $F\in M_2$, let
$\zeta_{v,F}$ be the normalization of
$\left(F\otimes I_2\right)\rho_v\left(F^*\otimes I_2\right)$.
The condition that $\zeta_{v,F}$ is unsteerable from Alice to Bob
for finite POVMs for every such $F$ is equivalent to $v\le1/2$.
For $0\le v\le1/2$, this unsteerability remains valid after any
further filter on Bob's side with positive success probability.
In particular, $0\le v\le1/2$ is a sufficient range for $\rho_v$
to be local under the filtered rule.
\end{prop}

For the identity filter, the $v=1/2$ model for all POVMs follows from the
two-qubit Werner-state model by local unitary equivalence \cite{ZCh,Renner}.
For invertible filters on Alice's side at $v=1/2$, the cited models cover projective
measurements in the Alice-to-Bob direction
\cite[Eqs.~(22)--(23) and Appendix~B of the preprint]{Bowles2}, or all POVMs
in the reverse direction
\cite[Supplemental Material, Example~8, Eq.~(S248)]{ZKC}.
Proposition~\ref{prop:half} treats all finite Alice POVMs after every successful
filter on Alice's side. Appendix~\ref{app:filter} proves it using a Gaussian decomposition
with a prescribed mean and a rescaling chosen from Alice's success effect;
it also provides a detailed comparison with related steering criteria.

Put $\chi_0=\left(I_4-P_2\right)/3$ and
$\chi_1=\rho_{1/3}$. Both are separable. For a uniformly distributed rank-one
qubit projection $P$, $\EE\left[P\otimes P\right]$ is one-third of the
symmetric projection by unitary invariance. Partial transposition on Bob's side
takes the flip to $2P_2$, giving
$\EE\left[P\otimes\overline P\right]=\chi_1$, where the bar denotes
entrywise conjugation in the standard basis. Hence
$\EE\left[P\otimes\left(I_2-\overline P\right)\right]=I_4/2-\chi_1=\chi_0$.
For $1/3<v<1$ we shall use
\begin{equation}\label{eq:half}
 \rho_v=\left(1+\gamma_v\right)\chi_1-\gamma_v\chi_0,\qquad
 \gamma_v=\dfrac{3v-1}{2},\qquad \gamma_{1/2}=\dfrac14 .
\end{equation}

For each integer $m\ge1$, define
\begin{equation}\label{eq:seed}
 z_m=\dfrac1{5m-1},\qquad
 \sigma_m=\left(1+z_m\right)\chi_1-z_m\chi_0
          =\rho_{\left(1+2z_m\right)/3}.
\end{equation}

\begin{lemma}\label{lem:delay}
For every integer $m\ge1$, the state $\sigma_m$ has full rank,
and both marginals are $I_2/2$. Each of its
tensor powers up to order $m$ is local under filtering.
\end{lemma}
\begin{proof}
The assertions about rank and marginals follow from
$0<z_m\le1/4$ and the definition of $\rho_v$.
For locality, we adapt the pairing in
\cite[Proposition~1, Eq.~(17)]{ZC}. Fix $m\ge1$ and a visibility
$1/3<v<1$ for which $\rho_v$ is local under filtering, and put
$\gamma=\gamma_v$ as in \eqref{eq:half}.
For $0\le i\le m$, let $S_i$ be the average of
$\chi_1^{\otimes\left(m-i\right)}\otimes\chi_0^{\otimes i}$ over simultaneous
permutations of the $m$ copies on both sides. Each $S_i$ is separable.
For $0\le i<m$, replace one $\chi_1$ in this average by $\rho_v$.
Equation~\eqref{eq:half} gives the resulting state as
$T_i=\left(1+\gamma\right)S_i-\gamma S_{i+1}$.
Each $T_i$ is local under filtering, because tensoring with a separable
ancilla and taking convex mixtures preserve this locality, as shown
in the proof of Theorem~\ref{th:transfer}.

For $0<s\le\gamma$, expand
\[
 \left(\left(1+s\right)\chi_1-s\chi_0\right)^{\otimes m}
 =\sum_{i=0}^m c_iS_i,\qquad
 c_i=\binom mi\left(1+s\right)^{m-i}\left(-s\right)^i.
\]
The odd coefficients are negative. To pair each of them with the
preceding even coefficient, put $r_i=-c_{i+1}/\gamma$ for even $i<m$.
Then
\[
 c_iS_i+c_{i+1}S_{i+1}
 =\left[c_i-\left(1+\gamma\right)r_i\right]S_i+r_iT_i,
 \qquad
 \dfrac{\left(1+\gamma\right)r_i}{c_i}
 =\dfrac{\left(1+\gamma\right)\left(m-i\right)s}{\gamma\left(i+1\right)\left(1+s\right)}.
\]
The largest ratio occurs at $i=0$ and is at most one whenever
$s\le\gamma/\left[m\left(1+\gamma\right)-\gamma\right]$.
Thus all paired coefficients are nonnegative in this range.
If $m$ is even, the only unpaired term is $s^mS_m$, which is also positive.
Taking traces shows that the coefficients sum to one.
Proposition~\ref{prop:half} allows $v=1/2$, for which $\gamma=1/4$
and the upper endpoint is $s=z_m=1/\left(5m-1\right)$.
At this value, the expansion expresses $\sigma_m^{\otimes m}$ as a
convex combination of states that are local under filtering. Discarding copies proves
locality at all lower powers.
\end{proof}

\subsection{Ordinary and filtered violations of the seed}

A finite game $G_0$ specifies a finite scenario, a probability distribution on
input pairs and a payoff in $\left[0,1\right]$ for each input and output pair.
The score is the expected payoff, and the classical value $c\left(G_0\right)$
is its maximum over local tables. For a power of two $D$ and noise
$0\le\lambda\le1/2$, take $G_0$ to be the Khot--Vishnoi game \cite{KV}.
For each answer pair, average the winning indicator over the referee's
noise conditional on the inputs, assigning zero payoff to input pairs of
probability zero. This preserves all scores. For this game, the classical value
and the score of a suitable ordinary strategy on $P_D$ satisfy
\begin{equation}\label{eq:kv}
 c\left(G_0\right)\le D^{-\lambda/\left(1-\lambda\right)},\qquad
 \text{score on }P_D\ge\left(1-2\lambda\right)^2
\end{equation}
by \cite[Definition~1.2 and Theorems~4.1--4.2]{BRSW}.

\begin{lemma}\label{lem:upper}
For every integer $m\ge1$, the state $\sigma_m$ admits
an ordinary Bell violation with $\left\lceil80m\log\left(2m\right)\right\rceil$ copies and a filtered CHSH violation
with $10m$ copies.
\end{lemma}
\begin{proof}
Fix $m\ge1$ and put $F_m=\Tr\left(\sigma_mP_2\right)=\left(1+z_m\right)/2$.
For an integer $k\ge1$, let $D=2^k$.
Since $\Phi_2$ is an eigenvector of $\sigma_m$ with eigenvalue $F_m$,
grouping tensor factors by party gives
$\sigma_m^{\otimes k}\ge F_m^kP_D$, as in
\cite[Eqs.~(6)--(8)]{Pal} and
\cite[p.~042104-2, Eqs.~(5)--(7)]{CABV}.

\emph{An ordinary violation after finitely many copies.}
For $k\log2>2$, choose $\lambda=1/2-1/\log D$ in \eqref{eq:kv}.
Since the payoffs are nonnegative, the score is at least
$F_m^k\left(1-2\lambda\right)^2$ on $\sigma_m^{\otimes k}$.
The classical value is positive, since a positive payoff is possible
for an input of positive probability. The identities
\[
 1-\dfrac{\lambda}{1-\lambda}=\dfrac4{\log D+2},\qquad
 \log\left(2F_m\right)=-\log\left(1-\dfrac1{5m}\right)\ge\dfrac1{5m}
\]
give
\begin{equation}\label{eq:ratio}
 c\left(G_0\right)\le\dfrac{e^4}{D},\qquad
 \dfrac{\text{score on }\sigma_m^{\otimes k}}{c\left(G_0\right)}
 \ge\dfrac{4\left(2F_m\right)^k}{e^4\left(k\log2\right)^2}
 \ge\dfrac{4\exp\left(k/\left(5m\right)\right)}{e^4\left(k\log2\right)^2}.
\end{equation}
Take $k=\left\lceil80m\log\left(2m\right)\right\rceil$.
Since $\log\left(2m\right)\le m$, we have $k\le81m^2$, and the last bound is
at least
\[
 \dfrac{4\left(2m\right)^{16}}{e^4\left(81m^2\log2\right)^2}>1.
\]

\emph{A filtered CHSH witness.}
Take $k=10m$, so $DF_m^k=\left(2F_m\right)^k\ge e^2$.
Averaging $\sigma_m^{\otimes k}$ over $U\otimes\overline U$ with respect to Haar measure
for the unitary group $\mathcal U\left(D\right)$ preserves the overlap $F_m^k$
and gives the isotropic state
\begin{equation}\label{eq:twirl}
 aP_D+\left(1-a\right)\dfrac{I_{D^2}}{D^2},\qquad
 a=\dfrac{D^2F_m^k-1}{D^2-1}
\end{equation}
\cite[Sections~V--VI, Eqs.~(32) and~(43) of the preprint]{HH},
\cite[Section~III, Eq.~(13) of the preprint]{QBH}.
We adapt Popescu's two-coordinate projection for Werner states \cite{Popescu}.
For the isotropic state above, projecting onto the same two
coordinates on both sides retains weights $2a/D$ and $4\left(1-a\right)/D^2$, respectively.
The conditional state is $\rho_v$ with
\[
 Da\ge e^2-\dfrac{D}{D^2-1}>6,\qquad
 v=\dfrac{Da}{Da+2\left(1-a\right)}>\dfrac34.
\]
For the Pauli matrices $Z=\operatorname{diag}\left(1,-1\right)$ and
$X=\left(\begin{smallmatrix}0&1\\1&0\end{smallmatrix}\right)$,
use $A_0=Z$, $A_1=X$, $B_0=\left(Z+X\right)/\sqrt2$ and
$B_1=\left(Z-X\right)/\sqrt2$.
Their CHSH operator is
\[
 A_0\otimes\left(B_0+B_1\right)+A_1\otimes\left(B_0-B_1\right)
 =\sqrt2\left(Z\otimes Z+X\otimes X\right),
\]
whose expectation on $\rho_v$ is $2\sqrt2\,v>2$.
The difference between the unnormalized CHSH expectation and twice the success probability
is linear in the input state and has a positive Haar average.
There is therefore a fixed $U$ that gives a CHSH violation with positive success
probability on $\sigma_m^{\otimes k}$ itself.
The local unitaries and projections are fixed before the settings are
chosen.
\end{proof}

\subsection{Separating the orders by a local label}

Hidden nonlocality \cite{Popescu} can occur even for states that are local for
all POVMs \cite{Hidden}. We adapt the rare-label construction of
\cite[Proposition~4, Eqs.~(23)--(24)]{ZC} to prescribe both first-violation orders
while retaining full rank and maximally mixed marginals.
Write $\pi_d=I_d/d$. A channel is a completely positive trace-preserving
map between matrix algebras. Adjoints of channels are taken with respect
to the ordinary trace pairing.

\begin{lemma}\label{lem:flag}
For an integer $d\ge1$, let $\sigma,\nu$ be full-rank states on $\C^d\otimes\C^d$ with both
marginals $\pi_d$, and suppose Alice alone can convert $\nu$ to $\sigma$
by a channel. If $k_{\vo}\left(\sigma\right)=n$ and $k_{\vf}\left(\nu\right)=p$ with
$1\le p\le n<\infty$, then for some integer $N\ge0$ a full-rank state
on $\C^{\left(N+1\right)d}\otimes\C^d$ with maximally mixed marginals has
ordinary and filtered orders $n,p$, respectively. Any filtered witness for $\nu$ at $p$
can be used after a single preliminary projection on Alice's $p$ copies.
\end{lemma}
\begin{proof}
For $n=1$, take $N=0$ and use $\nu$ itself, pulling back the ordinary witness by the
adjoint of the channel. Suppose $n\ge2$. Put
$\sigma_t=\left(1-t\right)\sigma+t\,\pi_d\otimes\pi_d$ and choose $0<t<1$ so
small that a strict ordinary witness at $n$ survives this perturbation.
For $j=n-1$ and $D=d^j$, expansion gives
\begin{equation}\label{eq:reserve}
 \sigma_t^{\otimes j}=\left(1-t^j\right)\chi+t^j\pi_D\otimes\pi_D ,
\end{equation}
where $\chi$ is local under the ordinary rule because all remaining
terms use at most $j$ copies of $\sigma$ with product ancillas.

\emph{Recovering the filtered witness from the last label.}
For $N\ge1$, let $E_l$, $1\le l\le N+1$, be the coordinate projections on Alice's extra
register of dimension $N+1$. Set
\begin{equation}\label{eq:label}
 \gamma_N=\dfrac1{N+1}\left(\sum_{l=1}^N E_l\otimes\sigma_t+
                                  E_{N+1}\otimes\nu\right).
\end{equation}
This state has full rank and the stated marginals. To prepare it from
$\nu$, Alice chooses the label uniformly and retains $\nu$ when the last label occurs.
For every other label, she applies the given channel with probability $1-t$
and replaces her system by $\pi_d$ with probability $t$, since Bob
already has marginal $\pi_d$. These operations define a channel
$\Lambda_N:M_d\to M_{\left(N+1\right)d}$ on Alice's system that prepares $\gamma_N$ from $\nu$.
Pulling the lists back by its unital adjoint $\Lambda_N^*$ on each
copy gives $k_{\vf}\left(\gamma_N\right)\ge p$. Keeping only the last label
on all $p$ copies recovers $\nu^{\otimes p}$ with probability $\left(N+1\right)^{-p}$,
giving equality. Discarding the labels leaves $\left(N\sigma_t+\nu\right)/\left(N+1\right)$,
so the ordinary violation at $n$ persists for all sufficiently large $N$.

\emph{Choosing one label multiplicity for all ordinary tests.}
Fix $\ell>0$ with $\sigma_t,\nu\ge\ell I_{d^2}$. Every tensor product
$\rho$ of $j$ factors chosen from $\left\{\sigma_t,\nu\right\}$ satisfies
$\rho\ge\ell^j I_{D^2}$ and has both marginals $\pi_D$.
For $0\le A\in M_D$ put $B=\Tr_A\left(\left(A\otimes I_D\right)\rho\right)$.
Moving $A^{1/2}$ to both sides of $\rho$ gives
$B\ge\ell^j\Tr\left(A\right)I_D$, and Alice's marginal gives
$\Tr\left(B\right)=\Tr\left(A\right)/D$. Thus each nonzero $B$, after normalization
by its trace, belongs to the compact convex set
\[
 \mathcal K=\left\{\psi\in M_D:\Tr\left(\psi\right)=1,\ \psi\ge D\ell^j I_D\right\}.
\]
Each point of $\mathcal K$ is positive definite, so it lies in the relative
interior of a full-dimensional simplex of states in the real affine space
of trace-one Hermitian matrices. Finitely many such interiors cover
$\mathcal K$. Their vertices $\psi_1,\ldots,\psi_h$ have a convex hull
containing $\mathcal K$ \cite[p.~120401-4, case~(i)]{Bowles}.

For each $N\ge1$ put $r=\left(N/\left(N+1\right)\right)^j$,
the probability that the last label never occurs among the $j$ copies of
$\gamma_N$, and $\epsilon=1-r$, the probability that it occurs at least once.
The strings containing the last label, together with the product component
reserved by \eqref{eq:reserve} on the remaining strings, have total mass
$u=\epsilon+rt^j$. As $N\to\infty$ we have
$\epsilon\to0$ and $u\to t^j>0$. Fix $N$ large enough to retain the
ordinary witness at $n$ and to satisfy $\epsilon h\le u/D$.
This fixes the positive matrices
\[
 H_z=\epsilon\psi_z\quad\left(1\le z\le h\right),\qquad
 H_0=u\pi_D-\sum_{z=1}^h H_z\ge \left(\dfrac{u}{D}-\epsilon h\right)I_D\ge0 .
\]
Both the choice of $N$ and the matrices $H_z$ are independent of the experiment.

\emph{Using the product term to simulate the rare labels.}
For an arbitrary ordinary test on $\gamma_N^{\otimes j}$, compress Alice's POVMs
to each label string $w\in\left\{1,\ldots,N+1\right\}^j$, obtaining
$\left(A^w_{\cidx{i}{x}}\right)_i$ on $\C^D$. Off-diagonal blocks do not contribute,
and Bob's POVMs are common to all strings. Average Alice's POVMs
over the strings with no last label to obtain
$\left(\widetilde A_{\cidx{i}{x}}\right)_i$. In \eqref{eq:reserve}
the $\chi$ term gives local mass $r\left(1-t^j\right)$, and the product term pairs
Alice's response probabilities $q_{\cidx{i}{x}}=\tr_D\left(\widetilde A_{\cidx{i}{x}}\right)$ with Bob's state $\pi_D$.

Let $\mathcal W$ consist of the strings containing the last label.
For $w\in\mathcal W$, let $\rho_w$ be the tensor product with $\nu$ at
positions $k$ where $w_k=N+1$ and $\sigma_t$ elsewhere. Put
\begin{equation}\label{eq:Gamma}
 \Gamma_{\cidx{i}{x}}=\dfrac1{\left(N+1\right)^j}\sum_{w\in\mathcal W}
 \Tr_A\left(\left(A^w_{\cidx{i}{x}}\otimes I_D\right)\rho_w\right),\qquad
 \sum_i\Gamma_{\cidx{i}{x}}=\epsilon\pi_D .
\end{equation}
The strings containing the last label and the product term together give
$\Gamma_{\cidx{i}{x}}+rt^jq_{\cidx{i}{x}}\pi_D$.
By convexity of $\mathcal K$, every nonzero $\Gamma_{\cidx{i}{x}}$, after normalization
by its trace, lies in $\mathcal K$. Write
$\Gamma_{\cidx{i}{x}}=\epsilon\sum_{z=1}^h c_{\cidx{i,z}{x}}\psi_z$ with $c_{\cidx{i,z}{x}}\ge0$,
taking all coefficients to be zero if $\Gamma_{\cidx{i}{x}}=0$.
For each $x$, \eqref{eq:Gamma} gives $\sum_{i,z}c_{\cidx{i,z}{x}}=1$, so $c_{\cidx{z}{x}}=\sum_i c_{\cidx{i,z}{x}}\le1$.
For $1\le z\le h$, Alice uses the probabilities
$c_{\cidx{i,z}{x}}+\left(1-c_{\cidx{z}{x}}\right)q_{\cidx{i}{x}}$, and for $z=0$ she uses $q_{\cidx{i}{x}}$.
This choice adapts \cite[proof of Result~3, Eq.~(14)]{Sainz}.
Since $\sum_{z=1}^h c_{\cidx{z}{x}}H_z=\epsilon\pi_D$, we obtain
\[
 q_{\cidx{i}{x}}H_0+\sum_{z=1}^h\left[c_{\cidx{i,z}{x}}+\left(1-c_{\cidx{z}{x}}\right)q_{\cidx{i}{x}}\right]H_z
 =\Gamma_{\cidx{i}{x}}+q_{\cidx{i}{x}}\left(u-\epsilon\right)\pi_D .
\]
Here $u-\epsilon=rt^j$. For each nonzero $H_z$, Bob uses his POVMs
on $H_z/\Tr\left(H_z\right)$ with weight $\Tr\left(H_z\right)$. Adding the local
mass $r\left(1-t^j\right)$ gives total mass one. Thus every ordinary test on
$j=n-1$ copies is local. Discarding copies gives locality at earlier powers,
and the retained witness gives ordinary order $n$.
\end{proof}

\subsection{Uniform approximation in the reduced algebras}

The passage to the reduced algebras uses only the trace marginals.
The following estimate gives a uniform approximation on any family
for which the chosen experiment has a uniform positive lower bound on its success probability.

\begin{lemma}[Approximation with trace marginals]\label{lem:reduced}
Fix an integer $j\ge1$. Let $\A_{A,j}\subseteq\M_j$ and
$\A_{B,j}\subseteq\N_j$ be the minimal $j$-fold tensor powers of
the respective represented copies of $\A$. Let $\mathcal S$ be
a nonempty family of states on $C^*\left(\M_j,\N_j\right)$ whose full marginals
are $\tau_{A,j},\tau_{B,j}$.
Fix one finite experiment in the full factors, with effects
$a_{\cidx{i}{x}},b_{\cidx{h}{y}}$ and totals $A,B$ as in
\eqref{eq:totals}. Suppose that, for some $P_0>0$, its success
probabilities $P_\omega=\omega\left(AB\right)$ satisfy $P_\omega\ge P_0$
for every $\omega\in\mathcal S$. For each $\omega\in\mathcal S$,
denote its reported table by $q_\omega$.

For every $0<\eta<P_0/2$, there is one experiment with filter
operators and subsequent POVMs in $\A_{A,j},\A_{B,j}$, in the same
scenario, whose success probabilities $P'_\omega$ and reported tables
$q'_\omega$ satisfy, for every $\omega\in\mathcal S$,
\[
 \begin{gathered}
 P'_\omega\ge P_0-\eta>P_0/2,\\
 \max_{i,h,x,y}
 \left|q'_\omega\left(i,h\middle\vert x,y\right)
       -q_\omega\left(i,h\middle\vert x,y\right)\right|
 \le\frac{4\eta}{P_0}.
 \end{gathered}
\]
If the original experiment is ordinary, the approximating experiment
is ordinary. Consequently, a Bell inequality violated by a fixed
positive margin throughout $\mathcal S$ remains violated by a single
such reduced experiment. For a single state, the assertion applies
at every positive success probability, however small: take
$\mathcal S=\left\{\omega\right\}$ and $P_0=P_\omega$.
\end{lemma}
The uniformity in Lemma~\ref{lem:reduced} follows from an estimate that uses only
the trace marginals. Fix $j$ and $\mathcal S$ as in that lemma.
For an element $z$ of either local factor, put
$\left\|z\right\|_2=\tau\left(z^*z\right)^{1/2}$, where $\tau$ is $\tau_{A,j}$ on
$\M_j$ and $\tau_{B,j}$ on $\N_j$.
For effects $x,x'\in\M_j$, $y,y'\in\N_j$ and
$\omega\in\mathcal S$, Cauchy--Schwarz and the trace marginals give
\begin{equation}\label{eq:uniformKap}
 \begin{aligned}
 \left|\omega\left(xy\right)-\omega\left(x'y'\right)\right|
 &\le\left|\omega\left(\left(x-x'\right)y\right)\right|
       +\left|\omega\left(x'\left(y-y'\right)\right)\right|\\
 &\le\left\|x-x'\right\|_2+\left\|y-y'\right\|_2 .
 \end{aligned}
\end{equation}
Thus a single $L^2$ approximation controls the unnormalized entries
for every state in $\mathcal S$. The construction of reduced filter
operators and POVMs, and the passage to conditional tables, are given
in Appendix~\ref{app:reduced}.

\subsection{First violations in the fixed representation}

\begin{proof}[Proof of Theorem~\ref{th:orders} and its reduced-algebra extension]
Section~\ref{sec:pair} supplies the representation, identifies its local factor
types, and establishes the wildness of its vector states.
Fix positive integers $p,n$ satisfying \eqref{eq:region}.
We first construct the required matrix state and then apply the transfer theorem.

\emph{Choosing block sizes for the two prescribed orders.}
Put $m=n^2$, take $\theta=\sigma_m$ from \eqref{eq:seed}, and write
\[
 K_{\vf}=k_{\vf}\left(\theta\right),\qquad
 K_{\vo}=k_{\vo}\left(\theta\right).
\]
Lemmas~\ref{lem:delay} and~\ref{lem:upper} give
$n^2<K_{\vf}\le K_{\vo}<\infty$.
We seek positive integers $c\le b$ satisfying
\begin{equation}\label{eq:two-groups}
 \left(n-1\right)c<K_{\vo}\le nc,\qquad
 \left(p-1\right)b<K_{\vf}\le pb.
\end{equation}
These inequalities make blocks of $c$ copies have ordinary order
$n$ and blocks of $b$ copies have filtered order $p$: fewer
blocks contain too few copies for a violation, and excess copies can
be discarded at the prescribed order.
The condition $b\ge c$ also allows Alice to replace her last $b-c$
qubits by maximally mixed qubits. Since $\theta$ has both marginals
$I_2/2$, this channel converts $\theta^{\otimes b}$ to
$\theta^{\otimes c}\otimes\left(I_4/4\right)^{\otimes\left(b-c\right)}$.

For integers $q,K\ge1$ with $K>q^2$, the elementary estimate
\begin{equation}\label{eq:group}
 \left(q-1\right)\left\lceil\dfrac Kq\right\rceil
 \le\dfrac{\left(q-1\right)\left(K+q-1\right)}q<K
 \le q\left\lceil\dfrac Kq\right\rceil
\end{equation}
provides a suitable block size for order $q$.
The strict middle inequality follows from $K>\left(q-1\right)^2$.
Equation~\eqref{eq:region} gives $p\le n$. Choose
\[
 c=\left\lceil\dfrac{K_{\vo}}n\right\rceil,\qquad
 b=\max\left\{c,\left\lceil\dfrac{K_{\vf}}p\right\rceil\right\}.
\]
Since $K_{\vo}>n^2$ and $K_{\vf}>n^2\ge p^2$,
\eqref{eq:group} gives the first pair of inequalities in
\eqref{eq:two-groups}. It also gives the second pair provided
$\left(p-1\right)c<K_{\vf}$: $\left(p-1\right)b$ is the maximum of
$\left(p-1\right)c$ and $\left(p-1\right)\left\lceil K_{\vf}/p\right\rceil$, both then smaller
than $K_{\vf}$. When $p=1$, increase $b$ if necessary so that
$b\ge10m$; the second pair remains valid, and
Lemma~\ref{lem:upper} supplies a filtered one-block CHSH test.
It remains to verify $\left(p-1\right)c<K_{\vf}$, equivalently
$p\le\left\lceil K_{\vf}/c\right\rceil$. Since $K_{\vf}\le K_{\vo}\le nc$,
we already have $1\le\left\lceil K_{\vf}/c\right\rceil\le n$.

\emph{Verifying the block sizes for the stated range.}
We use the score estimate \eqref{eq:ratio} to obtain the bound on block sizes
needed for \eqref{eq:region}.
Put $L_n=\log\left(2n\right)$. If $n\le30L_n$, then \eqref{eq:region}
requires only $p=1$, so the remaining condition follows.
If $n>30L_n$, take $k=n\left\lfloor30nL_n\right\rfloor$ and use the game
in \eqref{eq:kv} with $D=2^k$ and $\lambda=1/2-1/\left(k\log2\right)$.
Here $k\log2>2$, so \eqref{eq:ratio} applies to
$\theta^{\otimes k}$. Moreover,
\[
 \exp\left(\dfrac{k}{5m}\right)
 \ge \left(2n\right)^6\exp\left(-\dfrac1{5n}\right)
 \ge\dfrac{\left(2n\right)^6}{2},\qquad
 k\le30n^2L_n.
\]
Consequently, the ratio of the score to the classical value is at least
\[
 \dfrac{4\exp\left(k/\left(5m\right)\right)}{e^4\left(k\log2\right)^2}
 \ge\dfrac{128n^2}{e^4\left(30L_n\log2\right)^2}
 >\dfrac{128}{e^4\left(\log2\right)^2}>1.
\]
Thus $K_{\vo}\le k$, $c\le\left\lfloor30nL_n\right\rfloor$ and
$K_{\vf}/c>n/\left(30L_n\right)$. Together with \eqref{eq:region}, this
proves $p\le\left\lceil K_{\vf}/c\right\rceil$, and hence all of
\eqref{eq:two-groups}.

\emph{Preparing the states for Alice's local label.}
Set $d=2^b$ and, after grouping by party, define states on
$\C^d\otimes\C^d$ by
\[
 \nu=\theta^{\otimes b},\qquad
 \sigma=\theta^{\otimes c}\otimes\left(I_4/4\right)^{\otimes\left(b-c\right)}.
\]
Both states have full rank, and both of their marginals are $I_d/d$.
The reset channel described above converts $\nu$ to $\sigma$.
Tensoring with product states does not change either order:
local effects can be evaluated in the ancillary states, and
the ancillary systems can be discarded.
Thus \eqref{eq:two-groups} gives
$k_{\vo}\left(\sigma\right)=n$ and $k_{\vf}\left(\nu\right)=p$.
Lemma~\ref{lem:flag} therefore gives, for the arbitrary pair $p,n$
satisfying \eqref{eq:region}, positive integers $d_A,d_B$ and a
full-rank state $\gamma$ on $\C^{d_A}\otimes\C^{d_B}$ with marginals
$I_{d_A}/d_A,I_{d_B}/d_B$ and orders
\[
 k_{\vf}\left(\gamma\right)=p,\qquad k_{\vo}\left(\gamma\right)=n.
\]
For $p=1$, its filtered witness can be the CHSH test just constructed.

\emph{Transferring the prescription while preserving the marginals.}
Apply Theorem~\ref{th:transfer} to $\gamma$ through power $n$,
retaining the specified CHSH witness when $p=1$, and denote the
resulting infinite-dimensional closed subspace by $\D\subseteq\HH$.
The matrix marginals are maximally mixed, so \eqref{eq:marg} gives
$\tau_A^{\otimes j},\tau_B^{\otimes j}$ as the full marginals of every state supported on
$\D^{\otimes j}$, for every $j\ge1$.
The equivalence of locality through power $n$ gives both first-violation
orders, including locality of all density operators on the earlier
tensor powers of $\D$.
The common strict witnesses at powers $p,n$ establish the stated uniformity.
Grouping before transfer keeps the representation fixed.

\emph{Uniform witnesses in the reduced algebras.}
At every power, a positive list in a represented reduced algebra
is also a list in the corresponding full factor. Thus locality
passes to all reduced lists with the prescribed totals.
For either prescribed witness, at power $j=p$ or $j=n$, let
$\mathcal S$ be the family of states supported on $\D^{\otimes j}$.
Their full marginals are $\tau_{A,j},\tau_{B,j}$, and their common
matrix restriction ensures that the fixed witness has the same table and the same
success probability $P>0$ throughout $\mathcal S$.
Apply Lemma~\ref{lem:reduced} with $P_0=P$, choosing the tolerance
small enough to preserve the strict violation.
This gives one experiment with reduced filter operators and
subsequent POVMs that yields a uniform violation on $\D^{\otimes j}$.
The ordinary witness remains ordinary, and the settings and
outcomes are unchanged, so a CHSH witness remains a CHSH witness.
These experiments also qualify under the convention allowing
all reduced positive lists with fixed totals.
\end{proof}

\section{The range of the Bell tables}\label{sec:range}

We prove Theorem~\ref{th:range}. The upper inclusions in part (a) use
only Alice's trace marginal and matrix approximation in her algebra.
The exact realizations of finite lists in part (b), obtained from matched
matrix corners, then give the reverse inclusions in part (a).
A countable family of such corners gives the single subspace in part (c).

\subsection{A single trace marginal gives both upper bounds}

\begin{lemma}\label{lem:moments}
Given finitely many POVMs in $L\left(G^j\right)$, $j\ge1$, the normalized traces
of any finite list of words in their effects can be approximated
arbitrarily closely by normalized matrix traces for POVMs in a single
matrix algebra with the same outcome sets.
\end{lemma}
\begin{proof}
We prove this instance of matricial approximation
\cite[Theorem~3.1 of the preprint]{DP} using finite quotients.
Fix a finite list of words and a positive tolerance. For each POVM $\left(E_i\right)_{i=1}^l$,
approximate $E_i^{1/2}$ in the strong-star topology by uniformly bounded
group polynomials $p_i$ using Kaplansky's density theorem and norm approximation.
To preserve positivity and normalization, for $\gamma>0$ put
\[
 R_i=p_i^*p_i+\dfrac{\gamma}{l}I,\qquad S=\sum_i R_i,\qquad
 E_i'=S^{-1/2}R_iS^{-1/2}.
\]
For fixed $\gamma$, these effects converge strongly to
$\left(E_i+\left(\gamma/l\right)I\right)/\left(1+\gamma\right)$ by continuous functional calculus.
First choose $\gamma$ small enough, and then choose approximants so that the
error in each word trace is less than half the tolerance.

Fix the polynomials, and write $\norm{p_i}_{\ell^1}$ for the sum of the
absolute values of the group coefficients of $p_i$. In every unitary
representation of $G^j$,
$\gamma I\le S\le\left(\gamma+\sum_i\norm{p_i}_{\ell^1}^2\right)I$.
Thus scalar polynomials approximate the inverse
square roots arbitrarily well in every listed trace, uniformly over
representations with a tracial state. To match the traces of the resulting group polynomials, choose a finite
quotient in which every nonidentity element of their supports remains nontrivial.

In each coordinate take a ball about $e$ in $G$ containing all
corresponding components of these elements.
Left multiplication by each generator is a partial bijection of the
ball, which extends to a permutation. The inverse permutations extend the reverse moves. Freeness gives a homomorphism from $G$ to the permutation group of the
ball, taking each free generator to its chosen permutation. Under this action,
each word in the ball sends $e$ to that word, since all its suffixes lie
in the ball. Use the product of the finite images for $G^j$.
The normalized regular trace of the quotient now agrees with the
original trace on these polynomials. Restoring the exact inverse square
roots in the quotient gives POVMs within the remaining tolerance by
the same uniform estimate. We pass only group polynomials to the quotient.
\end{proof}

\begin{proof}[Proof of the upper inclusions in Theorem~\ref{th:range}(a)]
Fix $j\ge1$ and a finite scenario. Let $\omega$ be a state on
$C^*\left(\M_j,\N_j\right)$ restricting to $\tau_{A,j}$ on
$\M_j$. For any effect $v\in\N_j$, the functional $u\mapsto\omega\left(uv\right)$ on $\M_j$
is positive and dominated by $\tau_{A,j}$, hence normal. The
Radon--Nikodym theorem for finite von Neumann algebras gives a unique
effect $\mathsf B\left(v\right)\in\M_j$ such that
\begin{equation}\label{eq:RN}
 \omega\left(uv\right)=\tau_{A,j}\left(u\mathsf B\left(v\right)\right)\qquad\left(u\in\M_j\right).
\end{equation}
Uniqueness gives $\mathsf B\left(I\right)=I$ and additivity on lists with sum at most
$I$. Thus the images of Bob's lists have a common total in Alice's algebra.

\emph{Ordinary experiments.}
For ordinary lists, apply Lemma~\ref{lem:moments} to Alice's POVMs and to
the images of Bob's POVMs under $\mathsf B$, all in
$\M_j\simeq L\left(G^j\right)$, and use, for $a,c\in M_d$,
\begin{equation}\label{eq:me}
 \tr_d\left(ac\right)=\ip{\Phi_d}{\left(a\otimes c^{\mathsf T}\right)\Phi_d},
\end{equation}
where the transpose is in the standard basis. This gives approximating
tables in $\PP_{\ME}$ \cite[Lemma~5.2 of the preprint]{AR}.

\emph{Filtered experiments.}
For filtered lists with totals $A,B$, put $C=\mathsf B\left(B\right)$. By
\eqref{eq:pull}, write $a_{\cidx{i}{x}}=A^{1/2}E_{\cidx{i}{x}}A^{1/2}$ and
$\mathsf B\left(b_{\cidx{h}{y}}\right)=C^{1/2}F_{\cidx{h}{y}}C^{1/2}$ for POVMs $E,F$ in $\M_j$.
By \eqref{eq:RN} the unnormalized entries are
\[
 \tau_{A,j}\left(A^{1/2}E_{\cidx{i}{x}}A^{1/2}C^{1/2}F_{\cidx{h}{y}}C^{1/2}\right).
\]
Include the binary POVMs $\left(A,I-A\right)$ and $\left(C,I-C\right)$ in
the approximation. Uniform polynomial approximation to $\sqrt t$
on $\left[0,1\right]$ lets us apply the lemma to these entries and restore
the matrix square roots. As the tolerance
tends to zero, take increasing matrix sizes $d$ by tensoring with
identities if necessary. Write $A_d,C_d$ for the approximants to $A,C$
and $\left(E_{\cidx{i}{x}}^{\left(d\right)}\right)_i$,
$\left(F_{\cidx{h}{y}}^{\left(d\right)}\right)_h$ for the corresponding POVMs in $M_d$.
Set
\[
 \psi_d=\left(A_d^{1/2}\otimes\left(C_d^{1/2}\right)^{\mathsf T}\right)\Phi_d,\qquad
 \norm{\psi_d}^2=\tr_d\left(A_d C_d\right)\longrightarrow\omega\left(AB\right)>0 .
\]
Equation~\eqref{eq:me} identifies the unnormalized entries:
\[
 \ip{\psi_d}{\left(E_{\cidx{i}{x}}^{\left(d\right)}
       \otimes\left(F_{\cidx{h}{y}}^{\left(d\right)}\right)^{\mathsf T}\right)\psi_d}
 =\tr_d\left(
 A_d^{1/2}E_{\cidx{i}{x}}^{\left(d\right)}A_d^{1/2}
 C_d^{1/2}F_{\cidx{h}{y}}^{\left(d\right)}C_d^{1/2}\right).
\]
These traces converge to the original unnormalized entries by the
moment approximation above.
For sufficiently small tolerances, the tables obtained from
$\psi_d/\norm{\psi_d}$ belong to $\PP_{\fd}$
and converge to the given table.
\end{proof}

\subsection{Exact realizations with both marginals fixed}\label{sec:exact-tables}

Use the fixed cylinder $Y$ and subgroup factors $\M_0,\N_0$ from
Section~\ref{sec:compression}. Let $\E=\delta_e\otimes\V$ for any
infinite-dimensional closed subspace $\V\subseteq L^2\left(Y,\nu\right)$.
Lemma~\ref{lem:wandering} gives \eqref{eq:indep} at $j=1$ for every
state supported on $\E$; no small-coefficient estimate is needed here.

\begin{lemma}[Matched corners]\label{lem:corner}
For projections $p\in\M_0$, $q\in\N_0$ of equal trace $t>0$,
embed $M_d$ unitally into each of $p\M_0p,q\N_0q$ for any $d\ge1$.
Write $P$ for the image of $P_d$ under the joint embedding. Then
$J=\left(d/t\right)\restr{P}{\E}$ is an isometry from $\E$ to $\HH$ with $pJ=qJ=J$. Every unit vector
in its range has matrix state $P_d$ and full marginals
$x\mapsto\tau_A\left(xp\right)/t$ on $\M$ and
$y\mapsto\tau_B\left(yq\right)/t$ on $\N$.

For positive weights $t_i$ summing to one and integers $D_i\ge1$
in a finite or countable list, take partitions of the identity into
orthogonal projections $\left(p_i\right),\left(q_i\right)$ of traces $t_i$ in the respective
subgroup factors. With the corresponding
isometries $J_i$ for $p_i,q_i,D_i$, the sum
$V=\sum_i\sqrt{t_i}J_i$ is an isometry, and the unit sphere of its range
lies in $\T$.
\end{lemma}
\begin{proof}
The subgroup factors are of type $\mathrm{II}_1$, so the indicated
projections and embeddings exist. For the images $e_{kl},f_{kl}$ of the standard matrix units ($1\le k,l\le d$),
we have $P=d^{-1}\sum_{k,l}e_{kl}f_{kl}$. It is a projection supported
on $pq$. Independence gives $\omega_\zeta\left(P\right)=t^2/d^2$ for every unit vector
$\zeta\in\E$, using $\tau_A\left(e_{kl}\right)=\tau_B\left(f_{kl}\right)=t\delta_{kl}/d$.
This proves the isometry assertion. Compression by the rank-one matrix
projection $P_d$ gives the asserted matrix state. For every unit vector $\zeta\in\E$ and every $x\in\M$,
independence from $\N_0$ gives
\[
 \ip{J\zeta}{xJ\zeta}
 =t^{-2}\sum_{k,l,m,n}\tau_A\left(e_{lk}x e_{mn}\right)\tau_B\left(f_{lk}f_{mn}\right)
 =\dfrac1{td}\sum_{k,l}\tau_A\left(e_{lk}x e_{kl}\right)
 =\dfrac{\tau_A\left(xp\right)}t .
\]
These equalities use $f_{lk}f_{mn}=\delta_{km}f_{ln}$ and traciality.
Interchanging the two algebras gives the other marginal.

For $i\ne l$ and $x\in\M$, $J_i^*xJ_l=J_i^*q_i x q_l J_l=0$,
and similarly $J_i^*yJ_l=0$ for $y\in\N$ using $p_i p_l=0$.
For every finite index set $F$, orthogonality gives
$\norm{\sum_{i\in F}\sqrt{t_i}J_i\zeta}^2=\left(\sum_{i\in F}t_i\right)\norm{\zeta}^2$
for $\zeta\in\E$. Hence the series for $V$ converges in operator norm,
$V^*V=I_{\E}$ and
$V^*xV=\sum_i\tau_A\left(xp_i\right) I_{\E}=\tau_A\left(x\right)I_{\E}$ by polarization
and normality. The same holds on Bob's side.
\end{proof}

\begin{proof}[Proof of Theorem~\ref{th:range}(b) and completion of part~(a)]
For a list as in Theorem~\ref{th:range}(b), fix a maximally entangled
realization of each ordinary target. For each filtered target, purify
a density matrix realizing it by adding an ancilla on one side and tensor
that side's POVMs with the identity on the ancilla. Compress the
two parties' POVMs to the respective Schmidt supports.
Choose $D$ divisible by every chosen ordinary local dimension
and no smaller than any resulting Schmidt rank. Let $J:\E\to\HH$
be the isometry supplied by Lemma~\ref{lem:corner} with $p=q=I$
and matrix size $D$, and set $\D=J\E$. For an ordinary target of local
dimension $d$, write $D=dm$ with an integer $m\ge1$ and identify
$\C^D$ with $\C^d\otimes\C^m$ using the standard bases by
$e_{\left(r-1\right)m+s}\mapsto e_r\otimes e_s$
($1\le r\le d$, $1\le s\le m$) on both sides. This identifies $\Phi_D$ with $\Phi_d\otimes\Phi_m$,
giving the ordinary targets. For a purified realization with Schmidt
coefficients $s_1,\ldots,s_k>0$, identify its two Schmidt bases with
the first $k$ standard vectors on the respective sides. With
$s_*=\max_{1\le i\le k} s_i$, Alice uses the contraction
$K=s_*^{-1}\operatorname{diag}\left(s_1,\ldots,s_k,0,\ldots,0\right)\in M_D$
\cite[p.~4 of the preprint]{Bennett}. Then
\begin{equation}\label{eq:schmidt}
 \left(K\otimes I_D\right)\Phi_D=\dfrac{1}{s_*\sqrt D}\sum_{i=1}^k s_i e_i\otimes e_i .
\end{equation}
The success probability is $1/\left(Ds_*^2\right)$. Complete the POVMs arbitrarily
outside the supports. These experiments realize the targets for every unit vector in $\D$, proving (b).
Ignoring extra copies gives the reverse inclusions in
\eqref{eq:rangeo} at every $j\ge1$.
Fix $j\ge1$ and $\xi\in\T$, and take a full-factor experiment on
$\omega_\xi^{\otimes j}$ with totals $A,B$ and success probability
$P=\omega_\xi^{\otimes j}\left(AB\right)>0$.
This state has marginals $\tau_{A,j},\tau_{B,j}$.
Apply Lemma~\ref{lem:reduced} with
$\mathcal S=\left\{\omega_\xi^{\otimes j}\right\}$ and $P_0=P$.
Its table can therefore be approximated in the same scenario
by reduced filter operators followed by reduced POVMs, with
ordinary approximants for an ordinary experiment.
Such experiments give reduced positive lists with common totals,
and every reduced positive list is admissible in the full factors.
The closures therefore agree under both reduced-algebra conventions.
\end{proof}

\begin{remark*}
The two closures in Theorem~\ref{th:range}(a) are already distinct for
three settings and two outcomes per party. For a nonsignalling table $p$ in this scenario, label
the settings by $x,y\in\left\{1,2,3\right\}$ and the outcomes by
$i,h\in\left\{0,1\right\}$. Write $p_{xy}=p\left(1,1\middle\vert x,y\right)$ and let
$p_{A,x},p_{B,y}$ denote the respective outcome-$1$ marginals.
The $I_{3322}$ Bell functional, in the normalization with local bound $0$, is
\[
 \begin{aligned}
 I_{3322}\left(p\right)={}&-p_{A,2}-p_{B,1}-2p_{B,2}
 +p_{11}+p_{12}+p_{21}+p_{22}\\
 &-p_{13}+p_{23}-p_{31}+p_{32}.
 \end{aligned}
\]
Vidick and Wehner proved $I_{3322}\left(p\right)\le1/4$ for every
$p\in\PP_{\ME}$, including general POVMs
\cite[Theorem~1 and Section~II]{VW}, whereas a finite-dimensional table
with $I_{3322}\left(p\right)>1/4$ is given by
\cite[Proposition~5.3 and Lemma~10.2]{ColI3322}.
Thus every ordinary experiment in part~(a) obeys this upper bound at
every copy number, while one experiment from part~(c), in which only Alice filters,
exceeds it on every unit vector in its fixed subspace.
\end{remark*}

\subsection{One subspace for all filtered targets}

The Schmidt filtering step is standard
\cite[p.~4 of the preprint]{Bennett}.
The additional assertion is that one infinite-dimensional subspace with
fixed full trace marginals serves every finite-dimensional target,
with each realizing experiment independent of the unit vector chosen
from that subspace.

\begin{proof}[Proof of Theorem~\ref{th:range}(c)]
Apply Lemma~\ref{lem:corner} to the same $\E$ with weights $t_n=2^{-n}$
and matrix sizes $D_n=n$ for $n\ge1$. Write $p_n,q_n$ for its paired
projections and $J_n$ for its isometries, and let
\[
 V=\sum_{n\ge1}2^{-n/2}J_n,\qquad \D=V\E .
\]
The lemma shows that $V$ is an isometry, that $\D$ is closed and
infinite-dimensional, and that its unit sphere lies in $\T$.
We keep this subspace fixed for all targets.

Fix a finite scenario and a target table $p\in\PP_{\fd}$ in that scenario.
Apply the purification and Schmidt-support compression from the proof
of part~(b), with an ancilla on Alice's side, to obtain a pure state
realizing $p$. Let $d\ge1$ be its Schmidt rank and let
$e_1,\ldots,e_d$ be the standard basis of $\C^d$. In Schmidt bases the
state is represented by the unit vector
\[
 \psi=\sum_{k=1}^d s_k e_k\otimes e_k,\qquad
 s_k>0,\qquad \sum_{k=1}^d s_k^2=1.
\]
Write $\left(E_{\cidx{i}{x}}\right)_i$, $\left(F_{\cidx{h}{y}}\right)_h$ for
the compressed POVMs in $M_d$, which realize $p$ on $\psi$.
Put $s_*=\max_{1\le k\le d}s_k$ and
$K=s_*^{-1}\operatorname{diag}\left(s_1,\ldots,s_d\right)\in M_d$.
Then $K$ is a positive contraction and
\[
 \left(K\otimes I_d\right)\Phi_d=\frac{\psi}{s_*\sqrt d}.
\]

Use the corner indexed by $n=d$. Let
$\iota_A:M_d\to p_d\M_0p_d$ and $\iota_B:M_d\to q_d\N_0q_d$
be its chosen embeddings, so $\iota_A\left(I_d\right)=p_d$ and $\iota_B\left(I_d\right)=q_d$.
Alice's successful filter operator is $K_A=\iota_A\left(K\right)$, fixed before
the settings are chosen; Bob keeps every run. To specify POVMs in the full factors,
choose one Alice outcome $i_0$ and one Bob outcome $h_0$, and put
\[
 \widetilde E_{\cidx{i}{x}}
 =\iota_A\left(E_{\cidx{i}{x}}\right)+\delta_{i,i_0}\left(I-p_d\right),\qquad
 \widetilde F_{\cidx{h}{y}}
 =\iota_B\left(F_{\cidx{h}{y}}\right)+\delta_{h,h_0}\left(I-q_d\right).
\]
Each list consists of positive operators and sums to $I$.
Thus the pulled-back effects
\[
 a_{\cidx{i}{x}}=K_A^*\widetilde E_{\cidx{i}{x}}K_A
      =\iota_A\left(KE_{\cidx{i}{x}}K\right),\qquad
 b_{\cidx{h}{y}}=\widetilde F_{\cidx{h}{y}}
\]
have setting-independent totals $K_A^*K_A\le I$ and $I$.

For any unit vector $\xi\in\D$, write $\xi=V\zeta$ with
$\zeta\in\E$ a unit vector. Orthogonality of the paired corners gives
$p_d\xi=q_d\xi=2^{-d/2}J_d\zeta$. The effects $a_{\cidx{i}{x}}$ are
supported on $p_d$, while Bob's added complement vanishes on the range
of $J_d$. The matrix state $P_d$ on that range therefore gives
\[
 \begin{gathered}
 \omega_\xi\left(a_{\cidx{i}{x}}b_{\cidx{h}{y}}\right)
 =2^{-d}\ip{\Phi_d}{\left(KE_{\cidx{i}{x}}K\otimes F_{\cidx{h}{y}}\right)\Phi_d}
 =\frac{2^{-d}}{d s_*^2}\,
       p\left(i,h\middle\vert x,y\right),\\
 \omega_\xi\left(K_A^*K_A\right)
 =2^{-d}\tr_d\left(K^2\right)=\frac{2^{-d}}{d s_*^2}>0.
 \end{gathered}
\]
Dividing by the success probability gives the reported table $p$.
The filter and POVMs depend on the target but not on $\xi$.
\end{proof}

\subsection{Prescribing the ordinary CHSH supremum}

An ordinary CHSH experiment uses self-adjoint contractions
$A_0,A_1\in\M$ and $B_0,B_1\in\N$. A self-adjoint contraction $C$
represents the binary POVM $\left(\left(I+C\right)/2,\left(I-C\right)/2\right)$ with outcomes $1,-1$.
For a state $\omega$ on $C^*\left(\M,\N\right)$, define
\[
 \mathsf H=A_0\left(B_0+B_1\right)+A_1\left(B_0-B_1\right),\qquad
 \CH\left(\omega\right)=\sup_{A_0,A_1,B_0,B_1}\omega\left(\mathsf H\right),
\]
where the supremum is over the indicated self-adjoint contractions.
We use the normalization with local bound $2$ and quantum bound
$2\sqrt2$ \cite{CHSH,Tsir}; it is twice that of
\cite[Eq.~(36)]{Schmidt}. The identity observables attain $2$, and
$\norm{\mathsf H}\le2\sqrt2$ for every such experiment, so
$2\le\CH\left(\omega\right)\le2\sqrt2$.

\begin{cor}\label{cor:chsh}
In the representation of Theorem~\ref{th:orders},
\[
 \left\{\CH\left(\omega_\xi\right):\xi\in\T\right\}=\left[2,2\sqrt2\right].
\]
\end{cor}
\begin{proof}
Choose a unit vector $\xi$ from the construction of
Corollary~\ref{cor:filtered-local} with $m=1$. Its ordinary tables are
local, so $\CH\left(\omega_\xi\right)=2$. The same construction gives
\eqref{eq:indep} at $j=1$ on $\xi$.
Choose unital copies of $M_2$ in $\M_0,\N_0$, and identify the joint
matrix algebra with $M_2\otimes M_2$. For $0\le v\le1$, put
\[
 \rho_v=\left(1-v\right)I_4/4+vP_2,\qquad \xi_v=2\rho_v^{1/2}\xi.
\]
By \eqref{eq:indep}, $\xi$ induces the normalized trace on this joint
matrix algebra. Hence, for each matrix observable $z$,
\[
 \ip{\xi_v}{z\xi_v}=\Tr\left(\rho_v z\right).
\]
In particular, $\norm{\xi_v}=1$ and its matrix state is $\rho_v$.

To check the full marginals, write
$T_v=2\rho_v^{1/2}=\sum_{k,l=1}^2 a_{kl}\left(v\right)f_{kl}$,
where $a_{kl}\left(v\right)$ are in Alice's matrix algebra and $f_{kl}$ are Bob's
standard matrix units. For $x\in\M$, independence from $\N_0$ and
traciality give
\[
 \omega_{\xi_v}\left(x\right)
 =\frac12\sum_{k,l=1}^2\tau_A\left(a_{kl}\left(v\right)^*x a_{kl}\left(v\right)\right)
 =\tau_A\left(x\left(\operatorname{id}\otimes\tr_2\right)\left(4\rho_v\right)\right)
 =\tau_A\left(x\right).
\]
The last equality uses the matrix marginal $I_2/2$ of $\rho_v$.
Interchanging the parties gives $\omega_{\xi_v}\left(y\right)=\tau_B\left(y\right)$ for
$y\in\N$. Thus $v\mapsto\xi_v$ is a norm-continuous path in $\T$,
starting at $\xi$ and ending at a vector with matrix state $P_2$ and
CHSH supremum $2\sqrt2$.

The uniform bound on $\mathsf H$ gives, for any unit vectors $\zeta,\zeta'\in\HH$,
\[
 \left|\CH\left(\omega_\zeta\right)-\CH\left(\omega_{\zeta'}\right)\right|
 \le4\sqrt2\,\norm{\zeta-\zeta'}.
\]
Consequently, the CHSH supremum is continuous along this path and takes
every value in $\left[2,2\sqrt2\right]$. The general bounds exclude all other values.
\end{proof}

\section{Discussion and open questions}\label{sec:discussion}

Fixing $\M,\N$ and both full trace marginals leaves all unconditioned
single-party statistics unchanged. The constructions nevertheless allow
Bell locality, the CHSH supremum and the first-violation orders to vary.
Wildness and these local data therefore do not determine Bell behaviour.
For the order prescriptions, locality below the prescribed powers and
the violations witnessed by the common experiments at those powers hold for every density
operator supported on the corresponding tensor power of the constructed
subspace. This includes pure states obtained by superposition and
arbitrary mixtures supported on those subspaces.

Joint irreducibility ensures that the complete family of product
expectations distinguishes normal preparations on $B\left(\HH\right)$: the freedom
left by the two marginals remains visible in joint correlations.
Haag duality imposes an additional rigidity: one marginal of a vector
preparation fixes the attainable tables and their success probabilities
under either rule at every copy number
(Proposition~\ref{prop:dual}).

The observable algebras also matter when the vector is held fixed.
Enlarging only Bob's algebra from $\N$ to $\M'$ can raise the ordinary
one-copy CHSH supremum from $2$ to $2\sqrt2$
(Proposition~\ref{prop:commutant}).
The marginals on the original pair remain unchanged; no tracial marginal
on $\M'$ is required. This enlargement changes Bob's allowed observables
and is distinct from filtering within the original pair.

The table closures in Theorem~\ref{th:range}(a) ensure that every finite
table considered there admits arbitrarily accurate
finite-dimensional realizations. These realizations may depend on the experiment
and the required accuracy. Wildness concerns the simultaneous representation
of all product expectations and excludes a single density-operator
realization on a tensor product of local representation spaces.
In part~(c), one fixed infinite-dimensional subspace supplies exact
one-copy filtered realizations of all finite-dimensional targets.
Each target has its own experiment and positive success probability,
both independent of the unit vector chosen in that subspace.

\subsection{Open questions}\label{sec:end}
For the fixed pair $\left(\M,\N\right)$ and the set $\T$ of unit vectors with both
trace marginals, can every pair of integers $1\le p\le n$ be realized as
\[
 k_{\vf}\left(\omega_\xi\right)=p,\qquad
 k_{\vo}\left(\omega_\xi\right)=n
 \qquad\left(\xi\in\T\right)\,?
\]
Theorem~\ref{th:orders} gives the sufficient region \eqref{eq:region}.
The first diagonal case beyond $\left(1,1\right)$, namely $\left(p,n\right)=\left(2,2\right)$, is not
covered by this sufficient region.

The subspaces providing locality in Corollary~\ref{cor:filtered-local}
may depend on the finite number of copies under consideration.
Is there a single $\xi\in\T$ with
$k_{\vo}\left(\omega_\xi\right)=\infty$, or even
$k_{\vf}\left(\omega_\xi\right)=\infty$?

\appendix
\section{A hidden-state model after arbitrary qubit filters}\label{app:filter}

We first construct the model in Proposition~\ref{prop:half} at $v=1/2$,
then extend it to $0\le v\le1/2$ by convexity and apply Bob's filter
to the hidden matrices. To prove the converse, we give a finite
projective-measurement steering witness for each $1/2<v\le1$.

\subsection{A Gaussian decomposition with a prescribed mean matrix}

The following lemma adapts the Gaussian step, truncation, and geometric
stopping construction of Zhang and Chen \cite[Eqs.~(5)--(8)]{Gaussian}
from the normalized identity matrix to an arbitrary common mean matrix.

\begin{lemma}\label{lem:means}
Let $d\ge1$ be an integer and let $\mathcal X$ be a finite nonempty
set of settings. For each $x\in\mathcal X$, let $\mathcal I_x$ be a finite
nonempty outcome set, let $\left(p_{\cidx{i}{x}}\right)_{i\in\mathcal I_x}$ be a
probability vector, and let $R_{\cidx{i}{x}}$ be rank-one projections on $\C^d$. Suppose
$B=\sum_i p_{\cidx{i}{x}}R_{\cidx{i}{x}}$ is independent of $x$. Then the lists
$p_{\cidx{i}{x}}\left(I_d+B-R_{\cidx{i}{x}}\right)$ have a common positive decomposition.
\end{lemma}
\begin{proof}
Fix one setting and suppress its label. Let $\gamma$ be the standard
complex Gaussian law on $\C^d$, with density
$\pi^{-d}e^{-\norm{z}^2}$ with respect to Lebesgue measure.
Fix $s>0$ and draw an initial label $J_0$ with law $\left(p_i\right)_i$.
We will construct a random vector $Z\in\C^d$ with law $\gamma$ and
\[
 \EE\left[ZZ^*\;\middle\vert\;J_0=i\right]=I_d+\dfrac{s}{e^s-1}\left(B-R_i\right)\qquad\left(p_i>0\right).
\]
The common law of $Z$ then gives response probabilities
by conditioning $J_0$ on $Z$ at each setting.
Given $J_0=i$, sample $Z_0$ from
$\mu_i=\gamma\left(\cdot\middle\vert\left\{z\in\C^d:\norm{R_i z}^2<s\right\}\right)$.
Keep $J_0$ fixed. At each step $k\ge0$, draw a fresh label $j$ with law
$\left(p_j\right)_j$ and an independent uniform sign, both independent of the past.
Given $Z_k=z$, set $Z_{k+1}=z'$ by
\begin{equation}\label{eq:step}
 z'=z\pm\mathrm i\sqrt s\,\dfrac{R_j z}{\norm{R_j z}} .
\end{equation}
Set $z'=z$ when the denominator vanishes. Write $K$ for the transition
kernel and $\mu=\sum_i p_i\mu_i$ for the law of $Z_0$. For a law $\eta$
and a Borel set $E\subseteq\C^d$, write
$\left(\eta K\right)\left(E\right)=\int K\left(z,E\right)\,\mathrm{d}\eta\left(z\right)$, with $K^0$ the identity kernel.

For fixed $j$, choose a unit vector $u_j$ spanning $\operatorname{ran}R_j$.
Under $\gamma$, $\norm{R_jz}^2=\left\lvert\ip{u_j}{z}\right\rvert^2$ is exponentially distributed
with mean one and is independent of the uniform phase of $\ip{u_j}{z}$ and
of $\left(I_d-R_j\right)z$. The update adds $s$ to the squared radius and rotates the
phase by an angle depending only on the radius and sign. It leaves the
perpendicular component unchanged. By the memoryless property of the exponential law, the resulting
law is $\gamma$ conditioned on $\norm{R_jz}^2\ge s$. In particular,
$\gamma K\ll\gamma$, so absolute continuity is preserved at every step.
Splitting the Gaussian law at $s$ and averaging over $j$ gives, with $q=e^{-s}$,
\[
 \gamma=\left(1-q\right)\mu+q\gamma K
       =\left(1-q\right)\sum_{k=0}^{m-1}q^k\mu K^k+q^m\gamma K^m
 \qquad\left(m\ge1\right).
\]
The remainder has mass $q^m\to0$. Choose $N$ independently of $J_0$ and
the chain, with $\mathbb P\left(N=k\right)=\left(1-q\right)q^k$ for $k\ge0$.
Then $Z=Z_N$ has law $\gamma$ for every setting.

Integrating the truncated exponential gives
$\int zz^*\,\mathrm{d}\mu_i\left(z\right)=I_d-sR_i/\left(e^s-1\right)$ for every $i$.
Since $R_j$ has rank one, averaging over
the sign and update index gives
$\EE\left[Z_{k+1}Z_{k+1}^*\;\middle\vert\;J_0,Z_k\right]=Z_kZ_k^*+sB$ almost surely.
Iterating and averaging over $N$, with $\EE\left[N\right]=1/\left(e^s-1\right)$,
proves the asserted identity for $Z=Z_N$.
For each setting $x$, apply the preceding construction separately and
let $r_s\left(i\middle\vert x,z\right)$ be a measurable version of the
conditional probability of the initial label $i$ given the output $z$.
For a tuple $\mathbf i=\left(i_x\right)_{x\in\mathcal X}\in\prod_{x\in\mathcal X}\mathcal I_x$, define
\[
 H^{\left(s\right)}_{\mathbf i}=\int zz^*
            \prod_{x\in\mathcal X} r_s\left(i_x\middle\vert x,z\right)\,\mathrm{d}\gamma\left(z\right).
\]
These matrices are positive and sum to $I_d$. For $x\in\mathcal X$, $i\in\mathcal I_x$, they satisfy
\[
 \sum_{\mathbf i:\,i_x=i}H^{\left(s\right)}_{\mathbf i}
 =\int zz^*r_s\left(i\middle\vert x,z\right)\,\mathrm{d}\gamma\left(z\right)
 =p_{\cidx{i}{x}}\left(I_d+\dfrac{s}{e^s-1}\left(B-R_{\cidx{i}{x}}\right)\right).
\]
When $p_{\cidx{i}{x}}=0$, both sides vanish. There are finitely many tuples and
$0\le H^{\left(s\right)}_{\mathbf i}\le I_d$ for all $s>0$. We can take a
common subsequential limit $\left(H_{\mathbf i}\right)_{\mathbf i}$ as
$s\downarrow0$. This limit satisfies
\[
 \sum_{\mathbf i:\,i_x=i}H_{\mathbf i}
    =p_{\cidx{i}{x}}\left(I_d+B-R_{\cidx{i}{x}}\right) .
\]
The deterministic response reports the coordinate $i_x$ of the hidden tuple.
\end{proof}

\subsection{Choosing the rescaling from Alice's success effect}

\begin{proof}[Proof of Proposition~\ref{prop:half}]
We first treat $v=1/2$. Let $F\in M_2$ be a nonzero contraction,
write $\zeta_F=\zeta_{1/2,F}$, and let
$\left(\left(E_{\cidx{i}{x}}\right)_i\right)_x$ be any finite family
of POVMs on Alice's filtered system. The pullback
effects $a_{\cidx{i}{x}}=F^*E_{\cidx{i}{x}}F$ have the common total $A=F^*F\ne0$.
Set $X_{\cidx{i}{x}}=a_{\cidx{i}{x}}^{\mathsf T}/\Tr\left(A\right)$ and
$\varrho=\sum_iX_{\cidx{i}{x}}=A^{\mathsf T}/\Tr\left(A\right)$. Define
$\Lambda:M_2\to M_2$ by $\Lambda\left(X\right)=X/2+\Tr\left(X\right)I_2/4$.
Alice's success probability $q_A$ and Bob's subnormalized states
conditional on her success satisfy
\begin{gather*}
 q_A=\Tr\left(\left(A\otimes I_2\right)\rho_{1/2}\right)=\dfrac{\Tr\left(A\right)}{2},\\
 \Tr_A\left(\left(E_{\cidx{i}{x}}\otimes I_2\right)\zeta_F\right)
 =\dfrac{\Tr_A\left(\left(a_{\cidx{i}{x}}\otimes I_2\right)\rho_{1/2}\right)}{q_A}
 =\Lambda\left(X_{\cidx{i}{x}}\right).
\end{gather*}
If $\varrho$ has rank one, then $X_{\cidx{i}{x}}=\Tr\left(X_{\cidx{i}{x}}\right)\varrho$,
so the single hidden matrix $\Lambda\left(\varrho\right)$ with response probabilities
$\Tr\left(X_{\cidx{i}{x}}\right)$ suffices. Otherwise, the unitary covariance of $\Lambda$
allows us to work in an eigenbasis of $\varrho$ and then conjugate the hidden
matrices back to the original basis. Write $\varrho=\operatorname{diag}\left(r_1,r_2\right)$ with $r_1\ge r_2>0$
and $r_1+r_2=1$.

\emph{Using complementary projections to obtain a common decomposition.}
We split $2\Lambda$ into a map whose images of the lists
$\left(X_{\cidx{i}{x}}\right)_i$ have a common positive decomposition
and a positive map whose values are diagonal.
For the whole family, choose strictly positive diagonal matrices $S,C\in M_2$ with $\Tr\left(S\varrho\right)=1$, to be specified below. Write
$S^{1/2}X_{\cidx{i}{x}}S^{1/2}=\sum_{\ell:\,c_x\left(\ell\right)=i}p_{\cidx{\ell}{x}}P_{\cidx{\ell}{x}}$,
where $\ell$ indexes the nonzero rank-one spectral summands at setting $x$,
$c_x\left(\ell\right)$ denotes the corresponding original outcome, and zero effects give empty sums.
Here $P_{\cidx{\ell}{x}}$ are projections and
$\sum_\ell p_{\cidx{\ell}{x}}=1$. In dimension two their complements also
have rank one, with common mean
\[
 B=\sum_\ell p_{\cidx{\ell}{x}}\left(I_2-P_{\cidx{\ell}{x}}\right)=I_2-S^{1/2}\varrho S^{1/2}.
\]
By Lemma~\ref{lem:means}, the complementary projections yield a common positive
decomposition of $p_{\cidx{\ell}{x}}\left(P_{\cidx{\ell}{x}}+B\right)$. Summing over
the spectral components of each original outcome gives $S^{1/2}XS^{1/2}+\Tr\left(SX\right)B$ for
$X=X_{\cidx{i}{x}}$. Congruence by $CS^{-1/2}$ thus gives such a decomposition
for the images $D\left(X_{\cidx{i}{x}}\right)$ under the map $D:M_2\to M_2$ defined by
\begin{equation}\label{eq:scaled}
 D\left(X\right)=C\left[X+\Tr\left(SX\right)\left(S^{-1}-\varrho\right)\right]C \qquad \left(X\in M_2\right).
\end{equation}
\emph{Matching the off-diagonal entries and controlling the remainder.}
Since $2\Lambda\left(X\right)$ and $X$ have the same
off-diagonal entries, we take $C$ with reciprocal diagonal entries.
For parameters $a,b,w>0$ to be chosen with $ar_1+br_2=1$, put
\[
 S=\operatorname{diag}\left(a,b\right),\qquad
 C=\operatorname{diag}\left(\sqrt w,\dfrac{1}{\sqrt w}\right),\qquad h=ar_1\in\left(0,1\right).
\]
Then $br_2=1-h$. For $X=\left(X_{ij}\right)_{i,j=1}^2$ in this basis, \eqref{eq:scaled} becomes
\[
 D\left(X\right)=\begin{pmatrix}
  w\left(2-h\right)X_{11}+w\left(1-h\right)\dfrac ba X_{22}&X_{12}\\[4pt]
  X_{21}&\dfrac{ha}{wb}X_{11}+\dfrac{1+h}{w}X_{22}
 \end{pmatrix}.
\]
For the diagonal matrix units $e_{11},e_{22}$ in this basis, impose
$D\left(e_{11}\right)_{11}=D\left(e_{22}\right)_{22}$ and $D\left(e_{11}\right)_{22}=D\left(e_{22}\right)_{11}$.
This reduces the positivity of $2\Lambda-D$ to two scalar bounds. The two equalities give
\[
 w\left(2-h\right)=\dfrac{1+h}{w},\quad w\left(1-h\right)\dfrac ba=\dfrac{ha}{wb}
 \quad\Longleftrightarrow\quad
 w^2=\dfrac{1+h}{2-h},\quad \dfrac ab=w\sqrt{\dfrac{1-h}{h}}.
\]
As $a=h/r_1$ and $b=\left(1-h\right)/r_2$, compatibility requires
\[
 \dfrac{r_1}{r_2}=\dfrac h{1-h}\dfrac ba
 =\left(\dfrac h{1-h}\right)^{3/2}\sqrt{\dfrac{2-h}{1+h}} .
\]
The right-hand side is continuous on $\left[1/2,1\right)$, equals one at the left endpoint, and tends
to infinity at the right endpoint. Since $r_1/r_2\ge1$, choose a solution $h\in\left[1/2,1\right)$ and take $a,b,w$ as above.
With $z=\sqrt{h\left(1-h\right)}$ and
$u=\sqrt{\left(2-h\right)\left(1+h\right)}=\sqrt{2+z^2}$, we obtain
\[
 D\left(X\right)=\begin{pmatrix}
  uX_{11}+zX_{22}&X_{12}\\
  X_{21}&zX_{11}+uX_{22}
 \end{pmatrix},\qquad
 0\le z\le\dfrac12,\qquad u\le\dfrac32 .
\]
Thus $L=2\Lambda-D$ satisfies
\[
 L\left(X\right)=\begin{pmatrix}
  \left(\dfrac32-u\right)X_{11}+\left(\dfrac12-z\right)X_{22}&0\\[4pt]
  0&\left(\dfrac12-z\right)X_{11}+\left(\dfrac32-u\right)X_{22}
 \end{pmatrix}.
\]
The bounds on $u,z$ make both coefficients nonnegative, so $L$ is positive.
For the same matrix units $e_{kk}$,
the positive matrices $\varrho_{kk}L\left(e_{kk}\right)$, $k=1,2$, give a common positive
decomposition of $L\left(X_{\cidx{i}{x}}\right)$ with response probabilities
$\left(X_{\cidx{i}{x}}\right)_{kk}/\varrho_{kk}$. Combine this with the decomposition
of $D\left(X_{\cidx{i}{x}}\right)$ and halve the hidden matrices to obtain
\eqref{eq:decomp} for $\Lambda\left(X_{\cidx{i}{x}}\right)$. The total
$\Lambda\left(\varrho\right)$ has trace one, so this gives an LHS model for $\zeta_F$.

\emph{Preserving the model under Bob's filter.}
Returning to the original basis, write
$\Lambda\left(X_{\cidx{i}{x}}\right)=\sum_\lambda r\left(i\middle\vert x,\lambda\right)H_\lambda$.
Conditioned on Alice's success, Bob's filter, a contraction $G\in M_2$,
succeeds with probability $q_B=\Tr\left(G\Lambda\left(\varrho\right)G^*\right)$.
If $q_B>0$, the new subnormalized states satisfy
\[
 \dfrac{G\Lambda\left(X_{\cidx{i}{x}}\right)G^*}{q_B}
   =\sum_\lambda r\left(i\middle\vert x,\lambda\right)
        \dfrac{GH_\lambda G^*}{q_B} .
\]
These hidden matrices are positive, and their traces sum to one. Use their nonzero
traces as weights and evaluate Bob's subsequent POVMs in
the normalized hidden states. This gives a local table.

\emph{Extending the visibility range and proving necessity.}
For $0\le v\le1/2$, write
$\rho_v=2v\rho_{1/2}+\left(1-2v\right)I_4/4$.
Both terms have marginal $I_2/2$ on Alice's side, so conditioning on her success
preserves the two weights and gives
\[
 \zeta_{v,F}=2v\zeta_F+
 \left(1-2v\right)\frac{FF^*}{\Tr\left(F^*F\right)}\otimes\frac{I_2}{2}.
\]
Combining the endpoint model with the product-state model gives an
LHS model for $\zeta_{v,F}$. Applying Bob's filter to these hidden
matrices as above preserves the model whenever its success probability
is positive. Thus $\rho_v$ is local under the filtered rule throughout
$0\le v\le1/2$.

To prove necessity, take $1/2<v\le1$ and $F=I_2$. We discretize the
projective-measurement steering witness in
\cite[discussion after Eq.~(11) of the preprint]{WJD}.
Let $\mu$ be the normalized area measure on the unit sphere
$S^2\subsetneq\R^3$, with $\left\lvert\cdot\right\rvert$ the Euclidean norm. For
$b\in\R^3$ with $\left\lvert b\right\rvert\le1$, the function $n\mapsto\left\lvert n\cdot b\right\rvert$
has mean $\left\lvert b\right\rvert/2$ and is $1$-Lipschitz. Partition $S^2$ into
finitely many cells of diameter at most $\eta$ with $0<\eta<v-1/2$.
Choose $n_j$ in cell $j$ and let $w_j$ be the $\mu$-mass of that cell. Then
$\sum_j w_j\left\lvert n_j\cdot b\right\rvert\le1/2+\eta<v$ for every $\left\lvert b\right\rvert\le1$.
For the Pauli triple $\boldsymbol\sigma$, put $Q_j=n_j\cdot\boldsymbol\sigma$.
Alice and Bob measure $Q_j^{\mathsf T}$ and $Q_j$, respectively, with outcomes $\pm1$.
By \eqref{eq:me} and tracelessness,
\[
 \sum_j w_j\Tr\left(\rho_v\left(Q_j^{\mathsf T}\otimes Q_j\right)\right)=v .
\]
In an LHS model, each hidden state with Bloch vector $b$ contributes
at most $\sum_j w_j\left\lvert n_j\cdot b\right\rvert$ since Alice's mean answer is in
$\left[-1,1\right]$. This contradicts the displayed identity.
\end{proof}

\subsection{Comparison with related steering criteria}

For invertible Alice filters, the all-POVM threshold $1/2$ in
\cite[Supplemental Material, Example~8, Eq.~(S248)]{ZKC} holds in the
Bob-to-Alice direction. In the Alice-to-Bob direction, the sufficient
all-POVM condition of Yujie Zhang~\cite[Theorem~2, Eq.~(30)]{ZhangChannels}
fails at $v=1/2$ for every invertible Alice filter with unequal singular
values, as the calculation below shows.

Ku et al.~\cite[Eq.~(12), Theorem~1 and Appendix~B, Eq.~(B1)]{Ku}
apply the channel on untrusted Alice's side before her POVM and allow arbitrary
bipartite input states. The quantifier over input states refers to the state before
the channel is applied; the property in Proposition~\ref{prop:half} concerns
successful filtering on Alice after preparation of the noisy state.
Hsu and Chen~\cite{HsuChen} study certification of steering- and
incompatibility-breaking channels.

At $v=1/2$, let $F$ be an invertible Alice filter with singular values
$s_1>s_2>0$, and write $\zeta_F=\zeta_{1/2,F}$ with the notation of
Proposition~\ref{prop:half}. Put $\delta=\left(s_1^2-s_2^2\right)/\left(s_1^2+s_2^2\right)$,
$D=1-\delta^2/4$ and $q=\left(1-\delta^2\right)/D$, so $0<\delta,q<1$.
Bob's marginal $\rho_{B,F}=\Tr_A\left(\zeta_F\right)$ has full rank.
Conjugating $\zeta_F$ by $I_2\otimes\left(2\rho_{B,F}\right)^{-1/2}$
gives a state with marginal $I_2/2$ on Bob's side.
Write $a\in\R^3$ for Alice's vector of Pauli means and
$C\in\R^{3\times3}$ for the matrix of two-party Pauli correlations in
this state. With $\mu$ the normalized area measure on the unit sphere $S^2\subsetneq\R^3$
and $\left\lvert\cdot\right\rvert$ the Euclidean norm,
put $J=2\int_{S^2}\left\lvert Cn\right\rvert\,\mathrm{d}\mu\left(n\right)+\left\lvert a\right\rvert$.
By \cite[Theorem~2, Eq.~(30)]{ZhangChannels}, $J\le1$ suffices for
unsteerability and is necessary when $a=0$. The singular value decomposition
and the $U\otimes\overline U$ invariance of $\rho_{1/2}$ for $U\in\mathcal U\left(2\right)$
allow us to reduce $F$ to $\operatorname{diag}\left(s_1,s_2\right)$ up to local unitaries.
In the standard basis, Bob's unitary $e_1\mapsto e_2$, $e_2\mapsto-e_1$
sends $\Phi_2$ to the singlet used in \cite{ZKC}. It commutes with
Alice's filter and preserves $\left\lvert a\right\rvert$ and the singular values of $C$.
Equation~(S247) in \cite[Supplemental Material, Example~8]{ZKC}, with
visibility $1/2$ and squared filter ratio $s_1^2/s_2^2$, gives
$\left\lvert a\right\rvert=3\delta/\left(4D\right)$ and singular values $\sqrt q/2,\sqrt q/2,q/2$
for $C$. Hence $\left\lvert Cn\right\rvert\ge q/2$ for every $n\in S^2$ and
\[
 J\ge q+\dfrac{3\delta}{4D}
 =1+\dfrac{3\delta\left(1-\delta\right)}{4D}>1 .
\]

\section{Verification of the experiment rules}\label{app:rules}

\begin{proof}[Proof of Remark~\ref{rem:experiment-rules}]
Let $\mathcal R,\mathcal S$ be commuting von Neumann algebras on a
Hilbert space $\KK$ with common identity $I$, and let $\rho$ be a state on
$C^*\left(\mathcal R,\mathcal S\right)$. We use the experiment rules
\eqref{eq:totals}--\eqref{eq:filter} for this pair and state.

\emph{Filters and positive lists.}
To verify \eqref{eq:pull}, let $0\le a\le A$ in $\mathcal R$.
For $\xi,\zeta\in\KK$, the form
$\left(A^{1/2}\xi,A^{1/2}\zeta\right)\mapsto\ip{\xi}{a\zeta}$ on
$\operatorname{ran}A^{1/2}$ is well-defined and bounded by the identity
form. Its representing effect on
$\overline{\operatorname{ran}A^{1/2}}$, extended by zero, belongs to
$\mathcal R$ because the form is invariant under the unitaries of $\mathcal R'$.
For a list with total $A$, these effects sum to the support projection
of $A$. Assigning its complement to one outcome gives the POVM in
\eqref{eq:pull}. The converse is immediate, and the same construction applies to $\mathcal S$.

\emph{A common probability law at fixed filters.}
Fix effects $A\in\mathcal R$, $B\in\mathcal S$ with $\rho\left(AB\right)>0$.
Take all finite positive decompositions of $A$ and $B$ as settings,
and assume that every finite selection gives a local table.
The product of the finite discrete outcome sets
is compact, and the space of probability measures on this product is weak-star compact.
The prescribed pair probabilities impose closed constraints on this set
because the corresponding cylinder sets are clopen. Every finite collection of
constraints is satisfied by a finite local model, which extends to all
settings by fixing outcomes at the unused settings. Compactness therefore
gives the required common probability law.

\emph{Operations before the settings.}
Suppose $\rho$ is local for every filtered test and consider a finite
protocol before the settings, with the shared randomness and separable
ancilla allowed in the remark.
First fix the shared randomness and take product ancillas. For each successful transcript
$r$, composing the local operations and evaluating in the local
ancillary states gives subunital completely positive maps $S_r,T_r$
from the output algebras into $\mathcal R,\mathcal S$. The pulled-back
POVMs have totals $S_r\left(I\right),T_r\left(I\right)$ and branch probability
$d_r=\rho\left(S_r\left(I\right)T_r\left(I\right)\right)$. Each branch with $d_r>0$ yields
a local table. Its weight after conditioning is $d_r/\sum_s d_s$,
where $s$ ranges over the successful transcripts. These weights are
independent of the settings. Averaging over the shared randomness or a mixture of product ancillas,
with weights adjusted by the success probabilities, again gives a convex
mixture. Finally, trace-norm approximation of a separable ancillary density
operator gives the conclusion by continuity at positive success
probability and the closedness of the local polytope.
\end{proof}

\section{Uniform approximation in the reduced algebras}\label{app:reduced}

\begin{proof}[Proof of Lemma~\ref{lem:reduced}]
Fix an integer $j\ge1$. Let $\A_{A,j}\subseteq\M_j$ and
$\A_{B,j}\subseteq\N_j$ be the reduced tensor-power algebras in
Lemma~\ref{lem:reduced}, and let $\mathcal S$ be a nonempty family of
states on $C^*\left(\M_j,\N_j\right)$ with marginals $\tau_{A,j},\tau_{B,j}$.
Fix a finite experiment in the full factors, with effects
$a_{\cidx{i}{x}},b_{\cidx{h}{y}}$ and totals $A,B$ as in
\eqref{eq:totals}. For each $\omega\in\mathcal S$, write
$P_\omega=\omega\left(AB\right)$ for its success probability. Assume
$P_\omega\ge P_0>0$ throughout $\mathcal S$, and denote the reported
table by $q_\omega$. Fix $0<\eta<P_0/2$.
For an element $z$ of either local factor, put
$\left\|z\right\|_2=\tau\left(z^*z\right)^{1/2}$, where $\tau$ is $\tau_{A,j}$ on
$\M_j$ and $\tau_{B,j}$ on $\N_j$.

Use \eqref{eq:pull} to express the experiment by the filter
operators $A^{1/2},B^{1/2}$ and subsequent POVMs in the full factors.
The reduced tensor powers are strongly dense in the respective
factors. For one of these POVMs, write its effects as $\left(E_i\right)_i$.
Kaplansky's density theorem in matrix amplifications approximates
the column $\left(E_i^{1/2}\right)_i$ in the strong-star topology by contractive
columns $\left(c_i\right)_i$ in the corresponding reduced algebra. Choose one
outcome $i_0$ and set
\[
 E_i'=c_i^*c_i+
       \delta_{i,i_0}\left(I-\sum_k c_k^*c_k\right).
\]
The resulting POVMs have the same outcomes, and their effects converge to those of
$\left(E_i\right)_i$. Perform this construction at every setting on both sides.
For filtered tests, also approximate $A^{1/2},B^{1/2}$ by positive
contractions in their respective reduced algebras, using the same
approximating filter at all settings on each side. For ordinary
tests keep both filters equal to $I$.
Bounded strong-star convergence passes to products, so the resulting
pulled-back effects and their totals converge as well.

Normality of the traces implies that the $L^2$ errors tend to zero.
We can therefore use \eqref{eq:uniformKap} to choose the approximants so that every
unnormalized entry and the success probability differ from their
original values by less than $\eta$, uniformly over $\mathcal S$.
Write $P'_\omega$ for the resulting success probability. Then
$P'_\omega\ge P_0-\eta>P_0/2$, so the reported table $q'_\omega$ is
defined for every $\omega\in\mathcal S$.
For any one entry, denote the original and approximating
unnormalized values by $r_\omega,r'_\omega$. Since
$0\le r_\omega\le P_\omega$, we have
\[
 \left|\frac{r'_\omega}{P'_\omega}
            -\frac{r_\omega}{P_\omega}\right|
 \le
 \frac{\left|r'_\omega-r_\omega\right|
       +\left(r_\omega/P_\omega\right)\left|P'_\omega-P_\omega\right|}
      {P_0-\eta}
 \le\frac{2\eta}{P_0-\eta}
 \le\frac{4\eta}{P_0}.
\]
A Bell functional is a finite linear combination of table entries,
so choosing $\eta$ sufficiently small preserves any common positive
violation margin.
\end{proof}

\section*{Statements and Declarations}
\addcontentsline{toc}{section}{Statements and Declarations}
\noindent\textbf{Funding.} This research received no funding.\par
\noindent\textbf{Data availability.} This article is theoretical and does not use research datasets.\par
\noindent\textbf{Conflict of interest.} The author declares that there is no conflict of interest.\par
\noindent\textbf{AI use.} During the preparation of this manuscript, the author used GPT 6.2 Astra to assist with finding the counterexample, polishing the language, and proofreading. The author independently checked all the arguments and takes full responsibility for the entire content of the manuscript.\par

\begingroup
\fontsize{9.25}{10.65}\selectfont
\renewcommand{\UrlFont}{\normalfont\sffamily}

\endgroup
\end{document}